\documentclass[11pt]{article}

\usepackage[utf8]{inputenc}
\usepackage[T1]{fontenc}
\usepackage{lmodern}
\usepackage[letterpaper,margin=1in]{geometry}
\usepackage{amsmath,amssymb,bm}
\usepackage{upgreek}
\usepackage{textcomp}
\usepackage{newunicodechar}
\usepackage{graphicx}
\usepackage{longtable,booktabs,array,calc}
\usepackage[labelfont=bf,labelsep=period,font=small]{caption}
\usepackage{authblk}
\usepackage{microtype}
\usepackage{xurl}
\usepackage[hidelinks]{hyperref}
\usepackage{setspace}

\providecommand{\real}[1]{#1}

\newunicodechar{−}{\ensuremath{-}}
\newunicodechar{ε}{\ensuremath{\upvarepsilon}}
\newunicodechar{β}{\ensuremath{\upbeta}}
\newunicodechar{×}{\ensuremath{\times}}
\newunicodechar{≥}{\ensuremath{\geq}}
\newunicodechar{ρ}{\ensuremath{\uprho}}
\newunicodechar{±}{\ensuremath{\pm}}
\newunicodechar{Δ}{\ensuremath{\Delta}}
\newunicodechar{π}{\ensuremath{\uppi}}
\newunicodechar{μ}{\ensuremath{\upmu}}
\newunicodechar{≈}{\ensuremath{\approx}}
\newunicodechar{χ}{\ensuremath{\upchi}}
\newunicodechar{↔}{\ensuremath{\leftrightarrow}}
\newunicodechar{ϕ}{\ensuremath{\upphi}}
\newunicodechar{σ}{\ensuremath{\upsigma}}
\newunicodechar{·}{\ensuremath{\cdot}}

\title{\bfseries Quantitative neuropathologic lesion measures enable identification of subgroups with frontal- or occipital-biased neurofibrillary tangle distributions and candidate genetic modifiers in Alzheimer's disease}

\author[a,*]{Lakmali Nadeesha Kumari Rathukohe Mudiyanselage}
\author[a]{Jiangyue Zhu}
\author[b,d]{Yuriko Katsumata}
\author[b,c]{David W. Fardo}
\author[b]{Ryan K. Shahidehpour}
\author[a]{Sen-Ching S. Cheung}
\author[b,e]{Peter T. Nelson}
\affil[a]{Department of Electrical and Computer Engineering, University of Kentucky, Lexington, KY 40506, USA}
\affil[b]{Sanders-Brown Center on Aging, University of Kentucky, Lexington, KY 40536, USA}
\affil[c]{Department of Biostatistics, University of Kentucky, Lexington, KY 40536, USA}
\affil[d]{Division of Biomedical Informatics, University of Kentucky, Lexington, KY 40536, USA}
\affil[e]{Department of Pathology and Laboratory Medicine, University of Kentucky, Lexington, KY 40536, USA}
\affil[*]{Corresponding author: \href{mailto:lakmali.nadeesha@uky.edu}{lakmali.nadeesha@uky.edu}}

\date{}

\begin{document}
\maketitle
\thispagestyle{empty}

\begin{abstract}
\noindent The anatomical pattern of Alzheimer's disease neuropathologic change (ADNC) varies from person to person, yet the genetic factors influencing the distribution of neocortical ADNC remain poorly understood. We analyzed Aβ amyloid plaque and neurofibrillary tangle (NFT) densities in eight brain regions from the University of Kentucky Alzheimer's Disease Research Center, and correlated the results with ADNC-associated gene variants. In a discovery cohort (\emph{n} = 259) with ADNC lesions quantified by digital image analysis, an unsupervised subtype-and-stage model, blind to genetic and clinical data, identified five subgroups based on regional distribution of NFTs. A non-overlapping validation cohort (\emph{n} = 226), with lesions scored by manual counts, showed a similar structure with a five-subgroup model. Two subgroups in the discovery cohort showed varying neocortical NFT distributions, either occipital-biased (\emph{n} = 50) or frontal-biased (\emph{n} = 34), a contrast not seen for Aβ plaques. A comparison of these groups across 19 ADNC-associated single nucleotide polymorphisms (SNPs) nominated four SNP candidates in the discovery cohort for group-level allelic differences. Of these, the genotype distribution of SNP rs7384878 (in a gene-dense region near PILRB and SPDYE3, on Chr. 7) also differed between frontal- and occipital-biased cases in the validation cohort (Bonferroni-corrected \emph{p} = 0.0019). Dosage of the A allele of SNP rs12590654 (within SLC24A4, on Chr. 14) was higher in frontal-biased cases in both cohorts (validation \emph{p} = 0.037, nominal; pooled Bonferroni-corrected \emph{p} = 0.0081). We conclude that common genetic variation may influence the neocortical distribution, and not only the presence, of NFT pathology.


\end{abstract}

\clearpage
\section{Introduction}

Alzheimer's disease neuropathologic change (ADNC) usually follows a stereotypic pattern in affected brains, but it is increasingly clear that many individuals show ``atypical'' patterns of pathology. The hallmarks of ADNC are amyloid-β (Aβ) plaques and neurofibrillary tangles (NFTs) (Hyman et al., 2012; Montine et al., 2012). Of the ADNC lesion subtypes and brain regions affected, NFT density in the cerebral neocortex is most strongly associated with cognitive impairment (Nelson et al., 2012). NFTs develop within neurons and are composed of insoluble polymers of tau protein. Braak NFT staging describes the hypothesized spread of NFTs in the course of ADNC, from brainstem, to entorhinal cortex, through limbic structures, into neocortical association areas and, finally, to primary sensory cortices (Braak et al., 2006; Braak and Braak, 1991). Thal Aβ phases describe a separate anatomical progression of Aβ deposition (Thal et al., 2002). These pathological staging systems indicate the sequential expansion of pathology in a ``typical AD case'', but they do not specify in detail how neocortical tau pathology spreads (e.g., frontal cortex versus occipital cortex).

Regional heterogeneity of NFT/tau pathology has been widely reported in AD cases, and is clinically important. In a large autopsy series, Murray et al. (2011) separated hippocampal-sparing, typical and limbic-predominant ADNC on the basis of regional NFT counts and showed that the subtypes differed in age at onset and death, sex distribution, clinical presentation and rate of decline; imaging studies found corresponding patterns of atrophy (Whitwell et al., 2012). Subsequent work has established that biologically defined AD subtypes recur across neuropathology, imaging and biomarker modalities (Ferreira et al., 2020). Non-canonical distributions of pathology are reflected by the clinical findings in ``Atypical AD'': posterior cortical atrophy is accompanied by disproportionate occipitoparietal NFT burden (Tang-Wai et al., 2004), and the behavioural/dysexecutive variant of AD presents with prominent frontal-type deficits and correlated frontal tau pathology (Ossenkoppele et al., 2015; Rhodus et al., 2022). Tau positron emission tomography (PET) scanning has likewise revealed distinct spatiotemporal trajectories of tau spread in living patients, including a posterior, occipitoparietal-predominant pattern (Vogel et al., 2021).

The underlying causes of this inter-individual spatial heterogeneity in ADNC are largely unknown. Genetic risk for AD/ADNC is relatively well characterized at the level of disease susceptibility: \emph{APOE} ε4 is the strongest common risk factor (Corder et al., 1993; Farrer et al., 1997), and genome-wide association studies (GWAS) have identified dozens of additional AD/ADNC-linked loci (Bellenguez et al., 2022; Kunkle et al., 2019). Genes linked to TDP-43 proteinopathy, such as \emph{GRN} and \emph{TMEM106B}, also modify neurodegeneration in aging brains (Brady et al., 2013; Rademakers et al., 2008; Van Deerlin et al., 2010). Whether any of these variants influence \emph{the location of} the neocortical ADNC, rather than \emph{the overall risk that} ADNC develops, has received little attention, in part because addressing this issue requires quantitative, region-level neuropathology linked to genotyping data in sufficiently large autopsy series. Further, an appropriate biostatistical method is needed to analyze autopsy-derived data in a rigorous and data-driven manner.

Disease-progression modeling methods can help address the second requirement. Event-based models infer orderings of biomarker abnormality from cross-sectional data (Fonteijn et al., 2012). Subtype and Stage Inference (SuStaIn) jointly estimates a spatial pattern (subtype) and a severity (stage) for each individual, which is useful because pattern and severity can be otherwise confounded in cross-sectional samples (Aksman et al., 2021; Young et al., 2018, 2024). These approaches were developed initially for analyzing imaging data and represent progression as a sequence of discrete threshold events, mostly disregarding the graded magnitude information such as are represented by quantitative digital neuropathology measures. Deep-learning models of whole-brain MRI, such as brain-age models built from tissue stiffness and volume maps (Claros-Olivares et al., 2025), use graded measurements directly but summarize each individual along a single axis rather than separating spatial subtypes.

Here we wanted to apply disease-progression modeling to help test the hypothesis that single nucleotide polymorphisms (SNPs) that were previously associated with AD/ADNC \emph{risk}, are also associated with the \emph{anatomic distribution} of ADNC. More specifically, we used continuous, brain-region-specific digital neuropathology data from the University of Kentucky Alzheimer's Disease Research Center (UK-ADRC) autopsy program to ask whether common ADNC-associated SNPs are associated with the neocortical distribution of ADNC. We thus (i) applied an unsupervised subtype-and-stage model with continuous, monotone regional trajectories to 14 regional Aβ and NFT measures; (ii) checked whether the same subgroup structure emerged independently in a second, non-overlapping UK-ADRC cohort scored with a different (manual lesion counting) protocol; and (iii) tested the resulting neuropathology distribution-related subgroups for differences in allele dosage and genotype distribution, focusing on a curated panel of candidate AD/ADNC-associated SNPs.

\section{Materials and methods}

\subsection{Autopsy cohorts and methods}

Participants were research volunteers who came to autopsy through the UK-ADRC community-based, longitudinal cohort (Schmitt et al., 2012, 2025). Two cohorts were used in the present study: the discovery cohort (``NEW'') comprised cases evaluated using the digital pathology protocol adopted in 2012, and the validation cohort (``OLD'') consisted of cases autopsied prior to 2012 (going back to 1985) that underwent silver staining and manual microscopic quantification of neuropathologic lesions and had associated genotype information.

\emph{Discovery cohort (``NEW'').} Regional pathology was quantified with a digital image-analysis pipeline that produces continuous regional density measures (lesion burden expressed relative to the tissue area examined) directly from scanned slides, rather than integer counts of individually identified plaques or tangles. Immunohistochemical analyses were conducted on 8-μm sections of formalin-fixed, paraffin-embedded brain tissue. Aβ pathology was detected using the monoclonal NAB228 antibody (mouse monoclonal, 1:1000; a gift from Dr. Edward Lee), while tau pathology was identified using PHF-1 (mouse monoclonal, 1:1000; provided by the late Dr. Peter Davies). Tissue sampling encompassed routinely collected neocortical regions, including the middle frontal gyrus (Brodmann area 9), superior and middle temporal gyri (BA 21/22), inferior parietal lobule (BA 40), and occipital cortex (BA 17/18/19). Immunostained sections were digitized at 40× magnification using either an Aperio ScanScope XT or Leica/Aperio AT-2 whole-slide scanner. Subsequent image processing and quantification were performed using the Leica/Aperio Genie software platform and specialized image-analysis algorithms developed for detecting and measuring neuropathologic lesions (Neltner et al., 2012; Shahidehpour et al., 2026). For tau analysis, ten separate square regions of interest (ROIs), each covering 4 mm², were selected across the cortical gray matter of each section. These sampling areas were distributed throughout the available tissue to provide broad regional coverage while minimizing overlap and excluding poorly preserved tissue, irregular staining, and processing artifacts. Tissue folds, vascular structures, and other non-neural components were omitted using manual exclusion tools. This sampling strategy reduced variability arising from differences in tissue composition and permitted consistent quantification across specimens. Regional Aβ and neurofibrillary tangle pathology were subsequently measured using stain-specific image-analysis procedures, with quantitative values expressed relative to the tissue area examined. Of the autopsies in the digital-pathology dataset, 264 had all 14 regional measures (listed below; Fig.~1B) together with genotype data. Five of these had all 14 measures at the control-anchored floor (\emph{z} = 0; Section~2.2) and were excluded by a predefined criterion, leaving 259 subjects.

\begin{figure}[!p]
\centering
\includegraphics[width=0.85\textwidth,height=0.70\textheight,keepaspectratio]{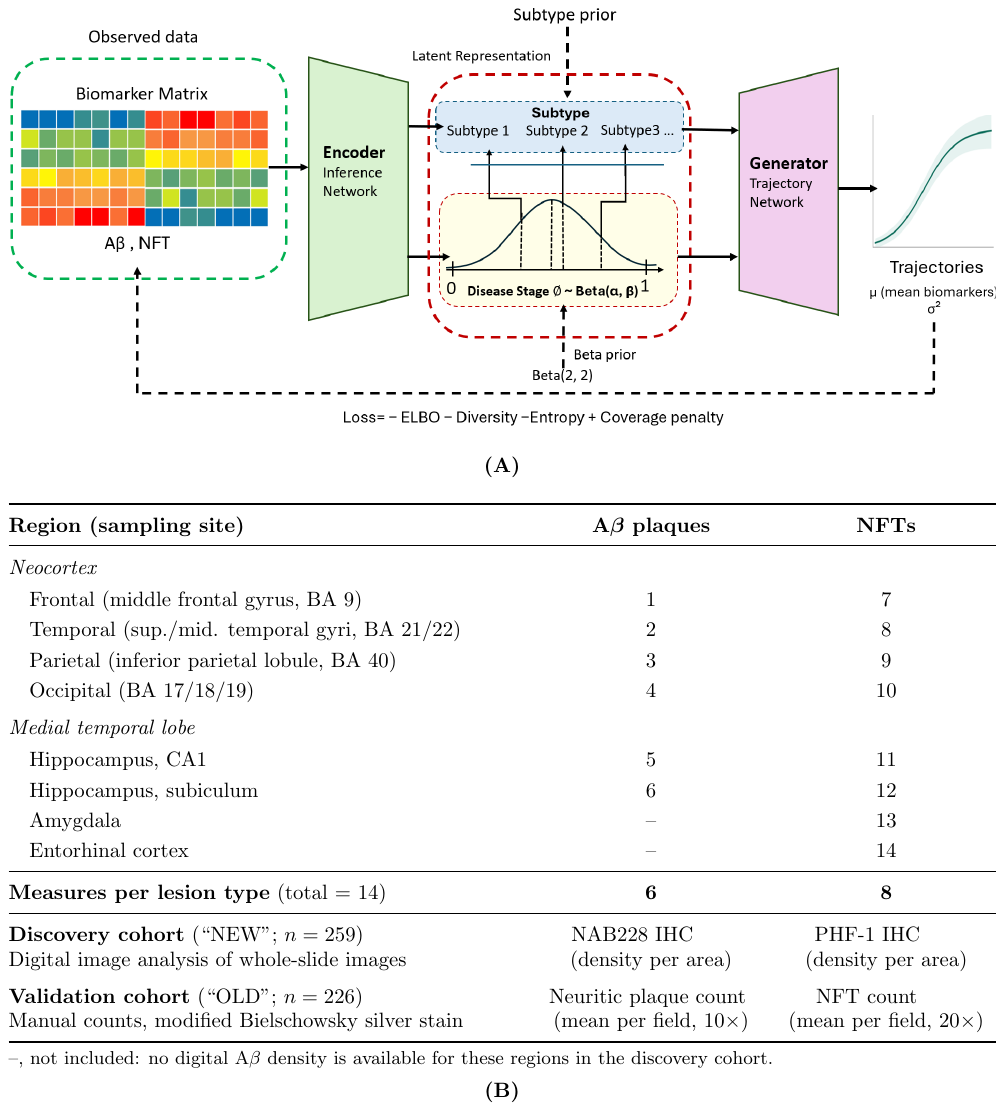}
\setcounter{figure}{1}\addtocounter{figure}{-1}
\caption{Study workflow and the regional neuropathology measures. (A) Overview of CONTINUUM, the subtype-and-stage model fitted independently to each cohort. Each subject's 14 regional measures are mapped by an encoder (inference network) to a posterior probability of membership in each subtype and, for each subtype, a Beta posterior over disease stage; a generator (trajectory network) maps a subtype--stage pair to the expected value and variance of each measure, constrained to be monotone non-decreasing with stage. The model is trained by minimizing a loss that combines the negative evidence lower bound (ELBO) with diversity and entropy terms and a coverage penalty (Supplementary Methods). Genotype and clinical data were never supplied to the model. (B) The 14 regional measures analyzed: six amyloid-β (Aβ) plaque measures (frontal, temporal, parietal and occipital neocortex, hippocampal CA1 and subiculum) and eight NFT measures (the same six regions plus amygdala and entorhinal cortex). In the discovery cohort (n = 259), Aβ (NAB228) and phosphorylated tau (PHF-1) immunostains were quantified by digital image analysis as lesion burden relative to the tissue area examined; in the validation cohort (n = 226), neuritic plaques and NFTs were counted on modified Bielschowsky silver-stained sections and expressed as the mean count per microscopic field (Section~2.1). Numbers 1--14 index the measures; --, not included (no digital Aβ density is available for the amygdala or entorhinal cortex in the discovery cohort). BA, Brodmann area; IHC, immunohistochemistry; NFT, neurofibrillary tangle.}
\label{fig:1}
\end{figure}

\emph{Validation cohort (``OLD'').} Participants in a non-overlapping cohort, autopsied before the digital pipeline was adopted, were scored with the UK-ADRC's earlier manual protocol, in which a neuropathologist counts diffuse plaques, neuritic plaques and NFTs per region by light microscopy, as described previously (Nelson et al., 2007; Neltner et al., 2012). Briefly, neuropathologic lesions were evaluated in 8-μm paraffin-embedded tissue sections prepared using a modified Bielschowsky silver staining procedure. Gallyas silver staining was also employed for assessment of neurofibrillary pathology in selected medial temporal regions. For each sampled region, diffuse and neuritic amyloid plaques were enumerated in five microscopic fields showing the highest lesion burden, using a 10× objective with an individual field area of 2.35 mm². NFTs were assessed separately at 20× magnification, corresponding to a field area of 0.586 mm², with counts likewise obtained from five fields exhibiting the greatest pathologic involvement. The regional value for each lesion type was calculated as the arithmetic mean of the five field counts. The neuritic plaque count of each region was used as its regional amyloid plaque measure. Of 241 validation autopsies with manual counts and genotype data, 231 had all 14 regional measures; five had all 14 measures at the control-anchored floor (z = 0, i.e., no regional value above the control median) and were excluded, leaving 226 subjects.

Cognitively normal control subjects were identified within each cohort from clinical diagnosis at the last evaluation before death (normal cognition, as opposed to mild cognitive impairment, impairment or dementia); they were used only to anchor the normalization described below. There were 64 such controls among the 264 discovery cohort subjects (62 retained after exclusion) and 36 among the 231 validation subjects (32 retained). Neuropathological diagnoses were taken from the UK-ADRC research records. For the validation cohort these included the CERAD neuritic plaque score (Mirra et al., 1991), Braak NFT stage (Braak et al., 2006; Braak and Braak, 1991), limbic-predominant age-related TDP-43 encephalopathy neuropathologic change (LATE-NC) (Nelson et al., 2019), diffuse Lewy body disease, hippocampal sclerosis of aging, severity of cerebral amyloid angiopathy and arteriolosclerosis, number of infarcts and brain weight. For the discovery cohort, the analysis dataset contained LATE-NC stage and a semiquantitative cortical Lewy body score (0--3) but not CERAD score or Braak NFT stage.

From each cohort, data were analyzed corresponding to 14 regional measures spanning both Aβ/plaque and tau/NFT lesions: six Aβ plaque measures (frontal, temporal, parietal and occipital neocortex, hippocampal CA1 and subiculum) and eight NFT measures (the same six regions plus amygdala and entorhinal cortex). In the discovery cohort, these were digital amyloid and NFT densities; in the validation cohort they were neuritic plaque and NFT counts. This panel covers neocortical, limbic and medial temporal regions and therefore allows amyloid-dominant, tau-dominant and regionally atypical patterns to be distinguished.

\subsection{Normalization}

All steps were applied identically to every region, separately within each cohort. For each measure, a linear regression on age at death was fitted in control subjects only, and every subject's value was age-corrected by removing this control-derived trend relative to the mean control age. Each age-corrected measure was then converted to a control-anchored \emph{z}-score: the location was the control median, and the scale was the standard deviation (SD) across the full cohort, floored at one-quarter of the median SD across measures (Supplementary Methods, Eqs.~S1--S2). The full-cohort SD was used because cognitively normal brains carry very few cortical NFTs, so a control-only SD for cortical NFT is small and unstable and would inflate ordinary NFT counts into extreme values, whereas Aβ is common in cognitively normal aging. A control-only scale would therefore place the two proteinopathies on incomparable footings. Negative \emph{z}-scores were set to zero, so that values express burden above the control median, and each measure was winsorized at its 99th percentile. Subjects at the floor on every measure (no evidence of above-control pathology anywhere) were excluded before modeling. Values were rescaled per measure to {[}0,1{]} for model input and transformed back to the \emph{z} scale for display.

\subsection{Genotypes}

We developed an ad hoc panel of SNPs that have been associated with AD/ADNC. Our main criterion for inclusion in this panel was that they represented all SNPs associated with AD risk at p\textless1×10\textsuperscript{-20} in the GWAS meta-analysis of Bellenguez et al., 2022. The panel also included rs1990622 at \emph{TMEM106B}, a risk locus for TDP-43 proteinopathy (Van Deerlin et al., 2010). The \emph{APOE}-defining SNPs were rs429358 and rs7412 (Supplementary Table~S2). SNPs were written as rsID\_effect allele, where the effect allele specifies the nucleotide at that locus whose copies (0, 1 or 2) were counted as dosage. For example, rs429358\_C and rs7412\_T are used to infer \emph{APOE} diplotypes and derive \emph{APOE} ε4 and ε2 allele counts (0, 1 or 2). The resulting panel initially comprised 25 SNPs.

Genotype data for the curated panel of SNPs was obtained from the Alzheimer's Disease Genetics Consortium (ADGC) and linked to participant IDs as described previously (Shade et al., 2024). Briefly, ADGC collaborators provided imputed genotype data in VCF data file formats aligned to the Genome Reference Consortium Human Build 38 (GRCh38). Genotype imputation was performed separately for each ADC batch (ADC 1-15) using the Trans-Omics for Precision Medicine (TOPMed) Imputation Server (Das et al., 2016). Of the 25 SNPs initially represented in the AD risk SNP panel, six SNPs (rs75932628\_A, rs1185453131\_A, rs11218343\_A, rs77834210\_G, rs114894665\_A and rs1056815951\_A) were observed as singletons in either cohort and were excluded, leaving 19 AD risk SNPs for all analyses.

\subsection{Unsupervised identification of neuropathological subgroups}

To find subgroups that differ in regional pattern while accounting for differences in overall severity, we used CONTINUUM (Continuous Optimal Neural Trajectory Inference for Neuropathological Unsupervised Modeling), a subtype-and-stage model that follows the premise of SuStaIn (Young et al., 2018) but represents progression with continuous trajectories (Fig.~1A; full specification in Supplementary Methods). Each subject is assumed to belong to one of \emph{K} latent subgroups (``subtypes'') and to have a latent disease stage between 0 and 1. Each subtype has, for each of the 14 measures, a continuous, piecewise-linear, monotone non-decreasing trajectory of expected burden as a function of stage, reflecting that regional pathology accumulates rather than reverses; monotonicity is imposed by construction (Runje and Shankaranarayana, 2023). Each trajectory starts near the control level at stage 0, and its value at stage 1 is learned freely, so stage is a relative severity axis within each subtype rather than a set of clinically defined thresholds. Observed measures are modeled as Gaussian around the trajectory value, with a variance that may change with stage (for each measure, the log-variance is a linear function of stage, learned and shared across subtypes; Supplementary Methods S2--S3). Unlike event-based models, which record when each measure crosses a threshold, these trajectories retain the graded magnitude of each regional measure and allow, for example, the stage at which frontal and occipital NFT burden diverge within a subtype to be read off directly.

The model was fitted by variational inference (Kingma and Welling, 2013): a neural-network encoder maps each subject's 14 measures to a probability of membership in each subtype and, for each subtype, a probability distribution over stage, and the trajectories are learned jointly. Penalty terms discourage subtypes from collapsing onto one trajectory or one dominant group, and a coverage-weighted shrinkage term prevents trajectories from rising spuriously in late stages that few subjects of that subtype occupy (Supplementary Methods). Each subject was assigned to the subtype with the highest posterior probability, and stage was taken as the posterior mean for that subtype; the full posterior was retained. Genotype, age, sex, cognitive scores, clinical diagnosis, \emph{APOE} ε4 carrier status and LATE-NC were never supplied to the model, so that their later association with subtypes could serve as model-blind evidence of biological relevance.

\emph{Number of subtypes.} For each \emph{K} from 1 to 12, ten-fold cross-validation, with folds stratified by clinical diagnosis, trained a separate model on each training partition and evaluated the held-out reconstruction log-likelihood, summarized as a cross-validation information criterion (CVIC; −2× the mean held-out log-likelihood, lower is better). To prevent held-out subjects from informing the scaling, all normalization parameters (Section 2.2) were estimated within each training partition and applied to the held-out partition, and the cross-validation was repeated with five random seeds. The selected \emph{K} was the smallest value whose cross-validated fit was within one standard error of the best value (the one-standard-error rule (Chen and Yang, 2021)), which favors parsimony in a cohort of moderate size. Because the value selected by this rule varied across seeds (Section 3.2), K = 5 was used for the final models in both cohorts as a parsimonious value within the selected range.

\emph{Independent fitting.} The model was fitted separately to each cohort from a fresh random initialization, with identical architecture, settings, normalization and selection procedure (Supplementary Methods). No setting was tuned on one cohort and reused on the other, and subtype labels (S1--S5) were assigned arbitrarily within each fit; labels in the two cohorts therefore carry no relationship until matched. Sensitivity to random initialization was assessed by refitting the final model in each cohort with five random seeds and comparing the solutions with the adjusted Rand index (ARI) after matching of labels (Section 3.2).

\subsection{Cross-cohort matching of subtypes}

Because the two protocols (density fractions versus counts) produce values on incompatible scales, each of the 14 measures was harmonized within each cohort by a rank-based inverse-normal transform, which places the measures of both cohorts on a common scale. Because each measure is transformed with its own distribution, the transformation preserves each subject's rank within a region but not magnitudes between regions (it reversed the raw frontal--occipital NFT order in 9.4\% of discovery and 14.4\% of validation subjects); it was therefore used only for cross-cohort matching, and the frontal/occipital classification of Section 2.8 uses raw counts. Subtypes were matched in this 14-dimensional space using a composite similarity score \emph{S}\textsubscript{ab} = 0.60 (ρ\textsubscript{ab}+1)/2+0.40 \emph{D}\textsubscript{ab}, where ρ\textsubscript{ab} is the Spearman correlation between the mean 14-region profiles of discovery subtype \emph{a} and validation subtype \emph{b}, and \emph{D}\textsubscript{ab} is a similarity derived from the multivariate energy distance between the subjects of the two subtypes (Székely and Rizzo, 2013). The weights were set a priori to favor profile shape over distributional overlap and were not tuned; the same five pairs were obtained for every weight on ρ from 0 to 0.9 (Supplementary Table S3). The one-to-one assignment that maximized total similarity was found with the Hungarian algorithm (Kuhn, 1955), and mutual nearest neighbors were recorded. A joint uniform manifold approximation and projection (UMAP) embedding (McInnes et al., 2018) was used for visualization only. The matching was cross-checked against trajectory shape.

\subsection{Genetic association with subtypes}

To limit the number of tests and to require cross-cohort agreement before any formal test, a two-stage procedure was used. First, in each cohort separately, a subtype-by-SNP association heatmap was computed (mean dosage in the subtype minus the cohort-wide mean), and the three SNPs with the highest and the three with the lowest relative dosage in each subtype were recorded. Second, under the cross-cohort subtype matching, any SNP that appeared among the top three in the same direction for both members of a matched pair became a formal hypothesis. Each hypothesis was tested within each cohort by comparing the subtype with all other subjects in the cohort (one-versus-rest). SNPs were coded additively as the number of copies of the effect allele (0, 1 or 2). The primary test was Firth penalized logistic regression of group membership on allele dosage, adjusted for age at death and sex (Firth, 1993; Heinze and Schemper, 2002), reported as an odds ratio (OR) per allele with a 95\% profile-likelihood confidence interval (CI). A 2-df genotypic test (penalized likelihood-ratio test of heterozygote and homozygote indicators), which does not assume an additive model, was reported as a secondary test. \emph{P}-values were corrected for the number of hypotheses within each cohort by the Benjamini--Hochberg procedure (Benjamini and Hochberg, 1995); we report \emph{q}-values and regard \emph{q} \textless{} 0.05 as significant. For the \emph{APOE} hypotheses (H3--H6), the tests were repeated with ε4 or ε2 allele count from the \emph{APOE} genotype in place of SNP dosage, with \emph{q}-values recomputed over the same eight hypotheses.

\subsection{Frontal- versus occipital-biased NFT distribution: discovery screen}

In the discovery cohort, pairwise scatter plots of every neocortical region against every other, for NFT and Aβ separately and colored by subtype, were inspected. Because the subtype-by-SNP heatmap suggested a reciprocal pattern between the occipital-biased (S4) and frontal-predominant (S5) subtypes beyond the formal hypotheses, mean dosage was compared directly between S4 and S5 for all 19 SNPs (difference S4 minus S5, bootstrap 95\% CI, two-sided Mann--Whitney test). This screen was used only to nominate candidates for testing in the validation cohort, not as a confirmatory test. For reporting, the four nominated SNPs were tested within the discovery cohort with the logistic and genotypic tests of Section 2.6 (S4 versus S5, adjusted for age at death and sex), with Bonferroni correction over the four SNPs.

\subsection{Frontal- versus occipital-biased NFT distribution: independent replication}

In the validation cohort, an ADNC-enriched subgroup was defined by a CERAD neuritic plaque score of B or C (Mirra et al., 1991) together with Braak NFT stage ≥ III (Braak and Braak, 1991), consistent with substantial ADNC under NIA-AA guidelines (Montine et al., 2012). Because this definition requires only the CERAD score, Braak NFT stage and the frontal and occipital NFT counts, it was applied to all 241 validation autopsies rather than only to the 226 modeled cases. Each case was classified from its raw manual counts as frontal-biased (frontal NFT count greater than occipital) or occipital-biased (occipital count greater than frontal); cases with equal counts were excluded. No subtype or stage from the model was used. Each of the four candidate SNPs was compared between occipital- and frontal-biased cases (difference occipital minus frontal) with the logistic and genotypic tests of Section 2.6, adjusted for age at death, sex and Braak NFT stage. Because this is a confirmatory test of four pre-specified SNPs, nominal \emph{p}-values are reported together with Bonferroni-corrected \emph{p}-values (four SNPs).

\subsection{Pooled analysis}

Discovery S4 (occipital-biased) and S5 (frontal-predominant) subjects were pooled with the frontal- and occipital-biased validation cases. Association was tested with the logistic and genotypic tests of Section 2.6, adjusted for age at death, sex and cohort, so that cohort and protocol could not drive the result, with Bonferroni correction over the four SNPs. Because the discovery subjects contributed to selecting the four SNPs, the pooled analysis is not independent of discovery and is interpreted together with the validation-only results.

\subsection{Statistical software}

Analyses were performed in Python.

\section{Results}

\subsection{Cohort characteristics}

The discovery cohort comprised 259 subjects and the validation cohort 226 subjects (Table~1). Validation subjects died younger than discovery subjects (mean 83.4 vs 85.9 years; \emph{p} \textless{} 0.001), more often had dementia at the last clinical evaluation (70.8\% vs 56.0\%; \emph{p} \textless{} 0.001), had lower final MMSE scores (median 21.5 vs 25; \emph{p} = 0.011) and more often carried \emph{APOE} ε4 (49.6\% vs 40.2\%; \emph{p} = 0.038). The proportion of women (61.1\% vs 57.5\%; \emph{p} = 0.43) and the frequency of LATE-NC stage ≥2 among assessed cases (41.3\% vs 34.0\%; \emph{p} = 0.19) were similar. In the validation cohort, 151 subjects (66.8\%) were at Braak NFT stage V--VI and 181 (80.1\%) had a CERAD score of B or C. The discovery cohort contained a larger share of cognitively normal subjects (23.9\% vs 14.2\%). The mean interval between the final clinical evaluation and death was 1.55 ± 1.59 years for digitally quantified cases and 1.16 ± 1.85 years for manually quantified cases; mean post-mortem intervals were 6.83 ± 8.93 and 5.65 ± 6.48 hours, respectively. After normalization, 29.0\% of all discovery entries and 16.0\% of all validation entries lay at the control-anchored floor (Supplementary Methods~S1).

\begingroup\footnotesize
\noindent\textbf{Table 1.} Characteristics of the discovery and validation cohorts.

\begin{longtable}[]{@{}
  >{\raggedright\arraybackslash}p{(\columnwidth - 6\tabcolsep) * \real{0.4766}}
  >{\raggedright\arraybackslash}p{(\columnwidth - 6\tabcolsep) * \real{0.2172}}
  >{\raggedright\arraybackslash}p{(\columnwidth - 6\tabcolsep) * \real{0.2202}}
  >{\raggedright\arraybackslash}p{(\columnwidth - 6\tabcolsep) * \real{0.0860}}@{}}
\toprule\noalign{}
\endhead
\bottomrule\noalign{}
\endlastfoot
Characteristic & Discovery (NEW) & Validation (OLD) & \emph{p} \\
& \emph{n} = 259 & \emph{n} = 226 & \\
Quantification protocol & Digital image analysis & Manual counts & -- \\
Regional Aβ measure & Amyloid density & Neuritic plaque count & -- \\
Age at death, years, mean (SD) & 85.9 (8.2) & 83.4 (8.0) & \textless0.001 \\
Female, \emph{n} (\%) & 149 (57.5) & 138 (61.1) & 0.43 \\
White race, \emph{n} (\%) & n/a & 220 (97.3) & -- \\
Education, years, mean (SD) & n/a & 14.2 (3.6) & -- \\
Clinical diagnosis at last evaluation, \emph{n} (\%) & & & \textless0.001 \\
Normal cognition & 62 (23.9) & 32 (14.2) & \\
MCI or impaired, not demented & 52 (20.1) & 22 (9.7) & \\
Dementia & 145 (56.0) & 160 (70.8) & \\
Not recorded & 0 & 12 (5.3) & \\
Final MMSE, median (IQR) {[}\emph{n}{]} & 25 (15--28) {[}252{]} & 21.5 (14.5--26.0) {[}209{]} & 0.011 \\
\emph{APOE} ε4 carriers, \emph{n} (\%) & 104 (40.2) & 112 (49.6) & 0.038 \\
Braak NFT stage 0--II / III--IV / V--VI, \emph{n} & n/a & 43 / 31 / 151 & -- \\
CERAD none / A / B / C, \emph{n} & n/a & 27 / 16 / 40 / 141 & -- \\
LATE-NC stage ≥2 / assessed, \emph{n} (\%) & 84/247 (34.0) & 45/109 (41.3) & 0.19 \\
Lewy body pathology, \emph{n} (\%) & 36 (13.9)\textsuperscript{a} & 41 (18.1)\textsuperscript{b} & -- \\
Hippocampal sclerosis of aging, \emph{n} (\%) & n/a & 23 (10.2) & -- \\
CAA moderate--severe / assessed, \emph{n} (\%) & n/a & 84/220 (38.2) & -- \\
Arteriolosclerosis moderate--severe / assessed, \emph{n} (\%) & n/a & 40/181 (22.1) & -- \\
Brain weight, g, mean (SD) & n/a & 1125 (140) & -- \\
\end{longtable}

Values are for the analyzed subjects. \emph{p}-values: Welch's \emph{t}-test (age), Mann--Whitney test (MMSE) and Pearson's χ\textsuperscript{2} test (categorical variables; clinical diagnosis tested across the three recorded categories). \emph{APOE} ε4 carrier status is from the clinically recorded genotype. MMSE codes 95--97 (discovery; 7 subjects) and an education code of 99 (validation; 1 subject) were treated as missing. Braak stage and CERAD score were missing for one and two validation subjects, respectively. \textsuperscript{a}Cortical Lewy body score ≥1 (0--3 scale). \textsuperscript{b}Diffuse Lewy body disease; the two Lewy body measures are not directly comparable. CAA, cerebral amyloid angiopathy; IQR, interquartile range; LATE-NC, limbic-predominant age-related TDP-43 encephalopathy neuropathologic change; MCI, mild cognitive impairment; MMSE, Mini-Mental State Examination; n/a, not available in the analysis dataset.
\endgroup

\subsection{Five neuropathological subgroups were identified independently in both cohorts}

With all normalization parameters estimated within the training partitions, the one-standard-error rule selected between three and six subtypes in the discovery cohort (median four) and between five and eight in the validation cohort (median six) across five random seeds. The seed-averaged CVIC curves decreased steeply up to K ≈ 4--5 and were nearly flat thereafter, so that the rule applied to the averaged curves selected K = 7 and K = 10 (Supplementary Fig. S1). Five subtypes were retained in both cohorts as a parsimonious solution within this range. Matching in the harmonized regional space paired every discovery subtype with one validation subtype (Table~2; Supplementary Fig.~S2). Four of the five pairs were mutual nearest neighbors. The exception was discovery S1 and validation S2: validation S2 was closer to discovery S4 (centroid distance 1.26 versus 1.61), but S1--S2 was retained by the globally optimal one-to-one assignment. In a joint embedding, the low-pathology pair formed an isolated cluster, whereas the four pathology-bearing subtypes overlapped in two dimensions, so their correspondence rests on the 14-dimensional matching rather than visual separation (Supplementary Fig.~S3).

\begingroup\footnotesize
\noindent\textbf{Table 2.} Cross-cohort correspondence between the five independently fitted CONTINUUM subtypes, established by matching in the harmonized 14-region space (Section~2.5) and cross-checked against trajectory shape. Sample size \emph{n} and mixture proportion π are reported for each cohort's own fit.

\begin{longtable}[]{@{}
  >{\raggedright\arraybackslash}p{(\columnwidth - 12\tabcolsep) * \real{0.1301}}
  >{\raggedright\arraybackslash}p{(\columnwidth - 12\tabcolsep) * \real{0.0862}}
  >{\raggedright\arraybackslash}p{(\columnwidth - 12\tabcolsep) * \real{0.0708}}
  >{\raggedright\arraybackslash}p{(\columnwidth - 12\tabcolsep) * \real{0.1368}}
  >{\raggedright\arraybackslash}p{(\columnwidth - 12\tabcolsep) * \real{0.0809}}
  >{\raggedright\arraybackslash}p{(\columnwidth - 12\tabcolsep) * \real{0.0707}}
  >{\raggedright\arraybackslash}p{(\columnwidth - 12\tabcolsep) * \real{0.4245}}@{}}
\toprule\noalign{}
\endhead
\bottomrule\noalign{}
\endlastfoot
\textbf{Discovery} & \textbf{NEW} & & \textbf{Validation} & \textbf{OLD} & & \textbf{Phenotype} \\
\textbf{subtype} & \emph{n} & π & \textbf{subtype} & \emph{n} & π & \\
S1 & 44 & 0.18 & S2 & 41 & 0.19 & Amyloid-dominant, low neocortical NFT \\
S2 & 34 & 0.13 & S4 & 40 & 0.18 & Late, high neocortical NFT \\
S3 & 97 & 0.34 & S3 & 57 & 0.21 & Low pathology burden \\
S4 & 50 & 0.19 & S1 & 43 & 0.20 & Occipital-biased \\
S5 & 34 & 0.16 & S5 & 45 & 0.22 & Frontal-predominant high NFT \\
\end{longtable}

Subtype numbers are arbitrary within each fit. Mixture proportions are the model's population-level estimates and need not equal \emph{n} divided by cohort size. Four of five pairs are mutual nearest neighbours in the harmonized space; the exception is discovery S1/validation S2 (Supplementary Fig.~S2).
\endgroup

Trajectory shape supported the matching for all five pairs (Fig.~2). The subgroups comprised: an amyloid-dominant group with substantial neocortical Aβ and comparatively low neocortical NFT (discovery S1, \emph{n} = 44; validation S2, \emph{n} = 41); a group with modest Aβ and a steep, late rise in neocortical NFT (discovery S2, \emph{n} = 34; validation S4, \emph{n} = 40); a low-pathology group, the largest in both cohorts (discovery S3, \emph{n} = 97; validation S3, \emph{n} = 57); an occipital-biased group in which occipital NFT rose earlier than frontal NFT along the progression axis (discovery S4, \emph{n} = 50; matched validation S1, \emph{n} = 43); and a frontal-predominant group with high neocortical NFT and an early, steep frontal NFT rise (discovery S5, \emph{n} = 34; validation S5, \emph{n} = 45). Subtype labels describe the discovery pattern; validation S1 matched discovery S4 across the 14 regional measures but did not reproduce the earlier occipital NFT rise (Fig.~3B). Relative group sizes were broadly preserved (Table~2).

\begin{figure}[!p]
\centering
\includegraphics[width=0.95\textwidth,height=0.70\textheight,keepaspectratio]{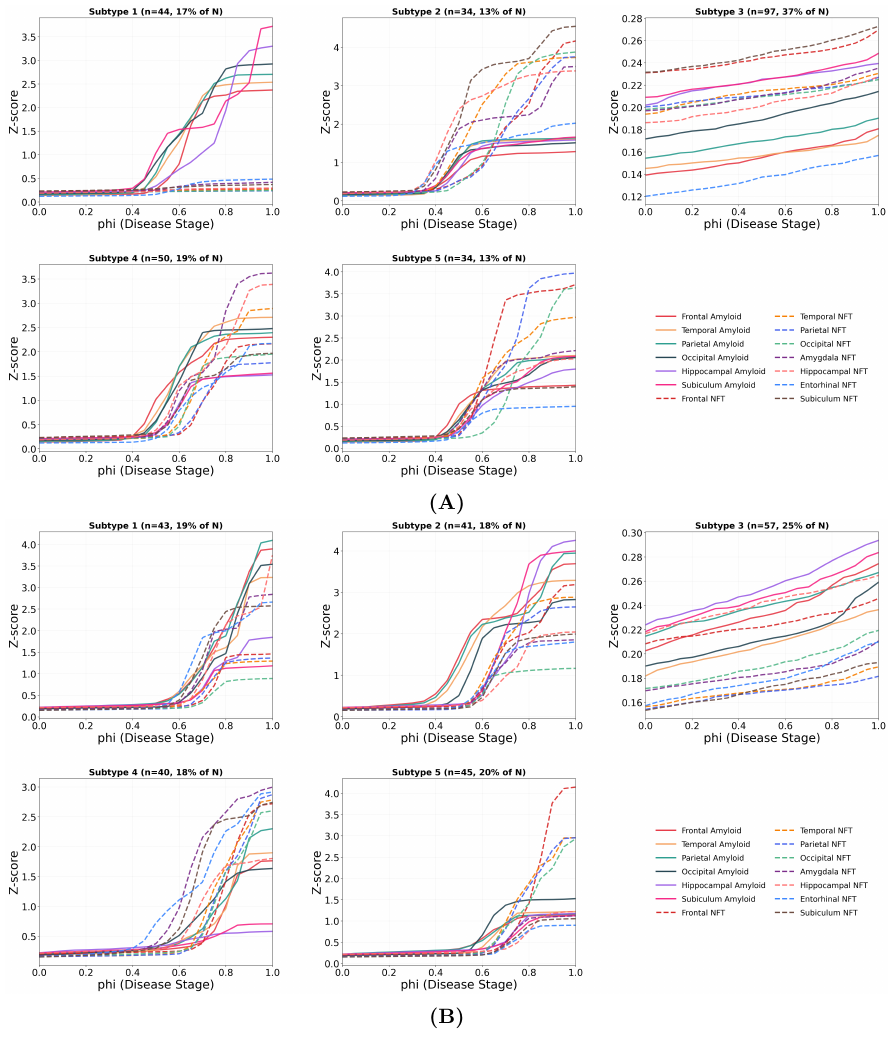}
\setcounter{figure}{2}\addtocounter{figure}{-1}
\caption{Regional trajectories of the five neuropathological subgroups. (A) Discovery (NEW) cohort, one panel per subtype. (B) Validation (OLD) cohort, one panel per subtype, in native validation numbering (matched pairs are given in Table~2). Each curve is the model's expected burden (\emph{z}-score scale) of one regional amyloid-β or NFT measure as a function of inferred stage.}
\label{fig:2}
\end{figure}

\begin{figure}[!p]
\centering
\includegraphics[width=0.95\textwidth,height=0.70\textheight,keepaspectratio]{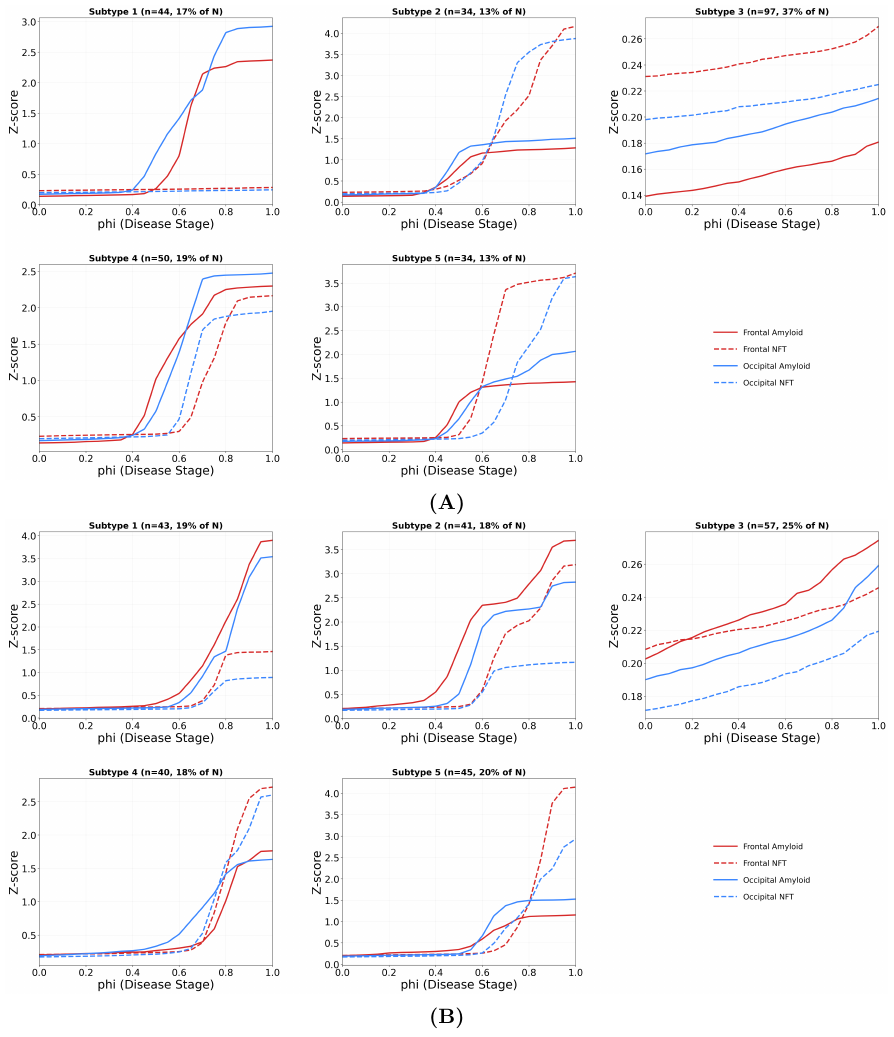}
\setcounter{figure}{3}\addtocounter{figure}{-1}
\caption{Frontal- versus occipital-region amyloid-β (solid) and NFT (dashed) trajectories, one panel per subtype. (A) Discovery (NEW) cohort. (B) Validation (OLD) cohort. Native subtype numbering of each cohort is shown; see Table~2 for correspondence.}
\label{fig:3}
\end{figure}

Refitting the final model with five random seeds populated all five subtypes in every run, with moderate agreement with the reported solution (ARI 0.49--0.68 in discovery and 0.54--0.92 in validation); the low-pathology subtype was the most stable (on average 88\% and 96\% of its subjects recovered). Removing the entropy penalty led to collapse (three or four populated subtypes; up to 249 of 259 discovery subjects in one subtype), whereas removing the diversity penalty had a modest effect (five populated subtypes; ARI 0.45--0.58 and 0.55--0.77). With no floor or a floor at \emph{z} = −0.5, five subtypes remained populated, subtype sizes were more even (largest discovery subtype 58--69 versus 83--93 subjects) and agreement with the reported solution was moderate (ARI 0.41--0.54 and 0.45--0.81), so the floor contributes to the size of the low-pathology subgroup. The mean posterior probability of the assigned subtype was 0.85 in discovery and 0.89 in validation (73\% and 78\% of subjects ≥ 0.8); restricted to these subjects, the discovery rs12590654\_A S4-versus-S5 association was retained (OR 0.32, 95\% CI 0.11--0.75; \emph{p} = 0.0081). In the validation cohort, inferred stage correlated with Braak NFT stage within each pathology-bearing subtype (Spearman ρ 0.49--0.76, all \emph{p} \textless{} 0.001) but not across all subjects (ρ = 0.07), consistent with stage being a relative severity axis within each subtype (Supplementary Table S3).

\subsection{Neocortical NFT, but not Aβ, separated along a frontal--occipital axis}

Frontal and occipital models of trajectories are shown for each subtype in Fig.~3. The occipital-biased and frontal-predominant subtypes showed opposite frontal--occipital NFT timing in the discovery cohort: occipital NFT rose before frontal NFT in S4, whereas frontal NFT rose earlier and more steeply in S5 (Fig.~3A). In the validation cohort, S5 reproduced the frontal lead, but S1 did not show an occipital lead (Fig.~3B); the replication analysis (Section 2.8) therefore classified validation cases directly from their regional NFT counts. At the subject level, pairwise plots of all neocortical regions in the discovery cohort showed that S4 and S5 cases fell on opposite sides of the identity line in the frontal-versus-occipital NFT panel, whereas no pair of regions separated subtypes comparably for Aβ (Fig.~4). Thus, the frontal--occipital ADNC difference is a feature of tau/NFT, but not amyloid plaque, pathologic distribution.

\begin{figure}[!p]
\centering
\includegraphics[width=0.85\textwidth,height=0.70\textheight,keepaspectratio]{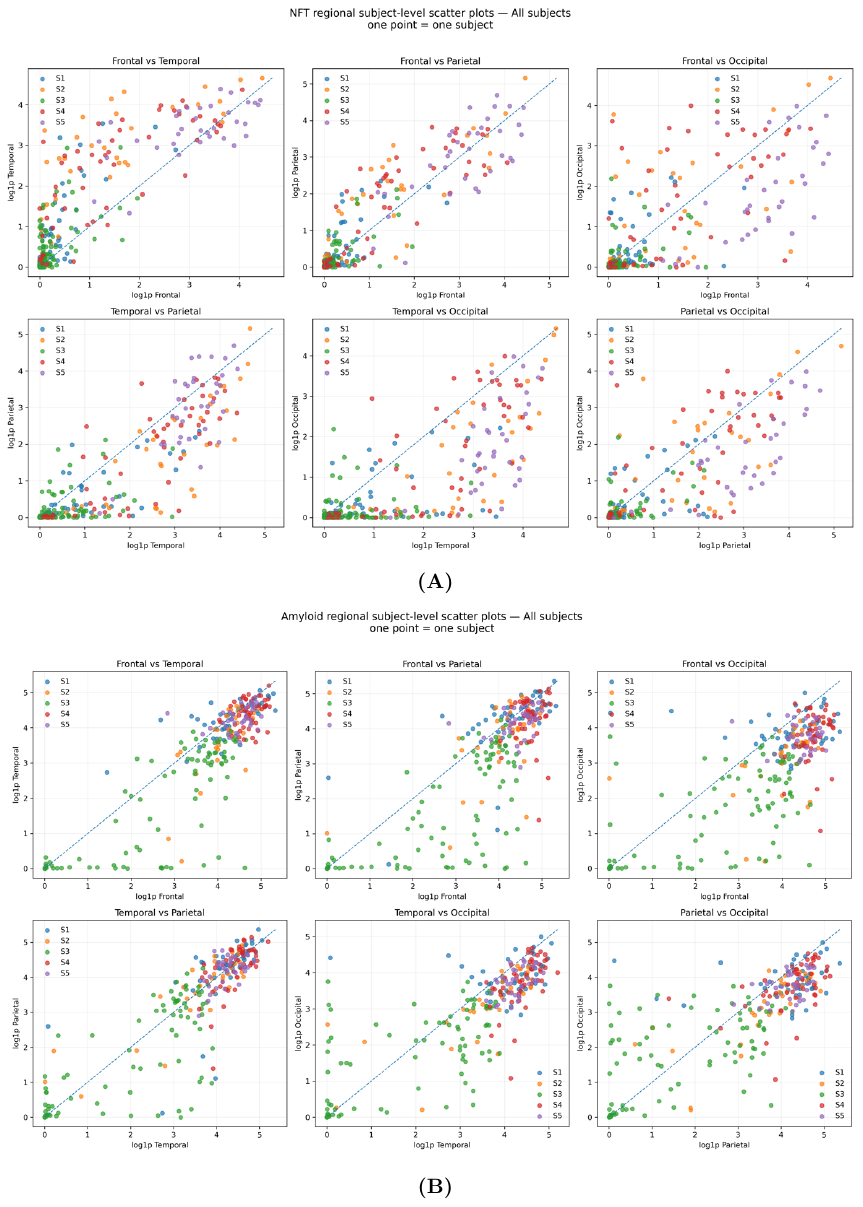}
\setcounter{figure}{4}\addtocounter{figure}{-1}
\caption{Pairwise regional scatter plots across all discovery-cohort subjects, coloured by subtype, for (A) NFT and (B) amyloid-β. Subtypes S4 and S5 separate on either side of the diagonal in the frontal-versus-occipital NFT panel; no comparably clean subtype separation is visible for amyloid-β in any regional pair.}
\label{fig:4}
\end{figure}

\subsection{Model-blind genetic association: negative association of APOE ε4 with the low-pathology subgroup}

The three SNPs with the highest and the three with the lowest relative dosage per subtype in each cohort (Fig.~5; Supplementary Table~S1) yielded eight SNP--direction combinations shared by matched subtype pairs: two for discovery S1/validation S2, one for S2/S4, two for S3/S3 and three for S4/S1. No SNP was shared by the two S5 subtypes, so no hypothesis was generated for that pair. Results are given in Table~3.

\begingroup\footnotesize
\noindent\textbf{Table 3.} Confirmatory testing of the eight cross-cohort--matched genetic hypotheses, tested independently within each cohort and corrected for eight comparisons (\emph{q}\textsubscript{8}). Subtype numbers refer to each cohort's own labeling (Table~2); H1--H8 refer to the same hypothesis in both panels. ORs are from Firth logistic regression adjusted for age at death and sex.

\textbf{(A) Discovery cohort (NEW).}

\begin{longtable}[]{@{}
  >{\raggedright\arraybackslash}p{(\columnwidth - 16\tabcolsep) * \real{0.0491}}
  >{\raggedright\arraybackslash}p{(\columnwidth - 16\tabcolsep) * \real{0.0769}}
  >{\raggedright\arraybackslash}p{(\columnwidth - 16\tabcolsep) * \real{0.1442}}
  >{\raggedright\arraybackslash}p{(\columnwidth - 16\tabcolsep) * \real{0.0962}}
  >{\raggedright\arraybackslash}p{(\columnwidth - 16\tabcolsep) * \real{0.1870}}
  >{\raggedright\arraybackslash}p{(\columnwidth - 16\tabcolsep) * \real{0.1068}}
  >{\raggedright\arraybackslash}p{(\columnwidth - 16\tabcolsep) * \real{0.1068}}
  >{\raggedright\arraybackslash}p{(\columnwidth - 16\tabcolsep) * \real{0.1122}}
  >{\raggedright\arraybackslash}p{(\columnwidth - 16\tabcolsep) * \real{0.1207}}@{}}
\toprule\noalign{}
\begin{minipage}[b]{\linewidth}\raggedright
H
\end{minipage} & \begin{minipage}[b]{\linewidth}\raggedright
Subtype
\end{minipage} & \begin{minipage}[b]{\linewidth}\raggedright
SNP
\end{minipage} & \begin{minipage}[b]{\linewidth}\raggedright
Direction
\end{minipage} & \begin{minipage}[b]{\linewidth}\raggedright
OR (95\% CI)
\end{minipage} & \begin{minipage}[b]{\linewidth}\raggedright
\emph{p}
\end{minipage} & \begin{minipage}[b]{\linewidth}\raggedright
\emph{q}\textsubscript{8}
\end{minipage} & \begin{minipage}[b]{\linewidth}\raggedright
2-df \emph{p}
\end{minipage} & \begin{minipage}[b]{\linewidth}\raggedright
2-df \emph{q}\textsubscript{8}
\end{minipage} \\
\midrule\noalign{}
\endhead
\bottomrule\noalign{}
\endlastfoot
H1 & S1 & rs5848\_T & lower & 0.80 (0.47--1.32) & 0.40 & 0.41 & 0.15 & 0.15 \\
H2 & S1 & rs4277405\_C & higher & 1.21 (0.77--1.93) & 0.41 & 0.41 & 0.10 & 0.12 \\
H3 & S2 & rs429358\_C & higher & 1.92 (1.02--3.58) & 0.044 & 0.087 & 0.024 & 0.048 \\
H4 & S3 & rs429358\_C & lower & 0.19 (0.10--0.35) & 3.9~×~10\textsuperscript{−9} & 3.1~×~10\textsuperscript{−8} & 4.0~×~10\textsuperscript{−9} & 3.2~×~10\textsuperscript{−8} \\
H5 & S3 & rs7412\_T & higher & 2.14 (1.05--4.47) & 0.037 & 0.087 & 0.066 & 0.11 \\
H6 & S4 & rs429358\_C & higher & 3.23 (1.88--5.69) & 2.1~×~10\textsuperscript{−5} & 8.4~×~10\textsuperscript{−5} & 2.8~×~10\textsuperscript{−5} & 1.1~×~10\textsuperscript{−4} \\
H7 & S4 & rs1990622\_G & higher & 1.51 (0.96--2.37) & 0.072 & 0.12 & 0.024 & 0.048 \\
H8 & S4 & rs7767350\_T & lower & 0.70 (0.40--1.16) & 0.17 & 0.22 & 0.089 & 0.12 \\
\end{longtable}

\textbf{(B) Validation cohort (OLD).}

\begin{longtable}[]{@{}
  >{\raggedright\arraybackslash}p{(\columnwidth - 16\tabcolsep) * \real{0.0491}}
  >{\raggedright\arraybackslash}p{(\columnwidth - 16\tabcolsep) * \real{0.0769}}
  >{\raggedright\arraybackslash}p{(\columnwidth - 16\tabcolsep) * \real{0.1442}}
  >{\raggedright\arraybackslash}p{(\columnwidth - 16\tabcolsep) * \real{0.0962}}
  >{\raggedright\arraybackslash}p{(\columnwidth - 16\tabcolsep) * \real{0.1870}}
  >{\raggedright\arraybackslash}p{(\columnwidth - 16\tabcolsep) * \real{0.1068}}
  >{\raggedright\arraybackslash}p{(\columnwidth - 16\tabcolsep) * \real{0.1068}}
  >{\raggedright\arraybackslash}p{(\columnwidth - 16\tabcolsep) * \real{0.1122}}
  >{\raggedright\arraybackslash}p{(\columnwidth - 16\tabcolsep) * \real{0.1207}}@{}}
\toprule\noalign{}
\begin{minipage}[b]{\linewidth}\raggedright
H
\end{minipage} & \begin{minipage}[b]{\linewidth}\raggedright
Subtype
\end{minipage} & \begin{minipage}[b]{\linewidth}\raggedright
SNP
\end{minipage} & \begin{minipage}[b]{\linewidth}\raggedright
Direction
\end{minipage} & \begin{minipage}[b]{\linewidth}\raggedright
OR (95\% CI)
\end{minipage} & \begin{minipage}[b]{\linewidth}\raggedright
\emph{p}
\end{minipage} & \begin{minipage}[b]{\linewidth}\raggedright
\emph{q}\textsubscript{8}
\end{minipage} & \begin{minipage}[b]{\linewidth}\raggedright
2-df \emph{p}
\end{minipage} & \begin{minipage}[b]{\linewidth}\raggedright
2-df \emph{q}\textsubscript{8}
\end{minipage} \\
\midrule\noalign{}
\endhead
\bottomrule\noalign{}
\endlastfoot
H1 & S2 & rs5848\_T & lower & 0.46 (0.23--0.82) & 0.0077 & 0.031 & 0.0081 & 0.022 \\
H2 & S2 & rs4277405\_C & higher & 1.15 (0.71--1.89) & 0.57 & 0.57 & 0.15 & 0.15 \\
H3 & S4 & rs429358\_C & higher & 1.89 (1.13--3.17) & 0.015 & 0.039 & 6.6~×~10\textsuperscript{−5} & 2.6~×~10\textsuperscript{−4} \\
H4 & S3 & rs429358\_C & lower & 0.21 (0.10--0.41) & 5.1~×~10\textsuperscript{−7} & 4.1~×~10\textsuperscript{−6} & 6.6~×~10\textsuperscript{−7} & 5.3~×~10\textsuperscript{−6} \\
H5 & S3 & rs7412\_T & higher & 2.38 (1.08--5.39) & 0.033 & 0.065 & 0.062 & 0.083 \\
H6 & S1 & rs429358\_C & higher & 1.65 (0.99--2.76) & 0.053 & 0.084 & 0.029 & 0.046 \\
H7 & S1 & rs1990622\_G & higher & 1.53 (0.96--2.47) & 0.076 & 0.10 & 0.023 & 0.046 \\
H8 & S1 & rs7767350\_T & lower & 0.74 (0.42--1.24) & 0.26 & 0.29 & 0.12 & 0.14 \\
\end{longtable}

Each subtype is compared with all other subjects in its cohort (one-versus-rest). Direction, higher or lower relative dosage in the subtype that generated the hypothesis. OR, odds ratio per copy of the effect allele for membership of the subtype (Firth penalized logistic regression adjusted for age at death and sex; 95\% profile-likelihood CI); 2-df, genotypic test; \emph{q}\textsubscript{8}, Benjamini--Hochberg-adjusted \emph{p} over the eight hypotheses within each cohort. rs429358\_C, APOE ε4-defining allele; rs7412\_T, APOE ε2-defining allele; rs5848\_T, GRN; rs1990622\_G, TMEM106B.
\endgroup

\begin{figure}[!p]
\centering
\includegraphics[width=\textwidth,height=0.70\textheight,keepaspectratio]{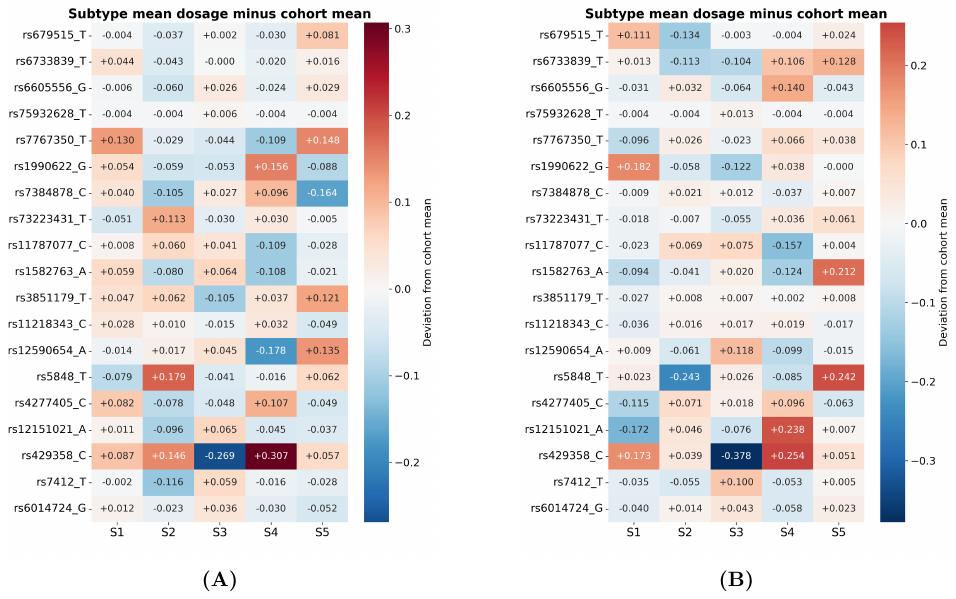}
\setcounter{figure}{5}\addtocounter{figure}{-1}
\caption{Independent, model-blind subtype--SNP association heatmaps used for hypothesis selection in the (A) discovery and (B) validation cohorts. Each cell reports the subtype's mean allele-dosage deviation from the cohort-wide mean for that SNP. The three SNPs with the highest and the three with the lowest relative dosage in each subtype are listed in Supplementary Table~S1.}
\label{fig:5}
\end{figure}

The clearest results related to \emph{APOE}. The low-pathology subgroup had markedly lower dosage of rs429358\_C (the APOE ε4-defining allele) in both cohorts (H4; discovery OR 0.19, 95\% CI 0.10--0.35, \emph{q} = 3.1 × 10\textsuperscript{−8}; validation OR 0.21, 95\% CI 0.10--0.41, \emph{q} = 4.1 × 10\textsuperscript{−6}). ε4 allele count from the \emph{APOE} genotype gave the same result (discovery OR 0.16, 95\% CI 0.09--0.30, \emph{q} = 3.2 × 10\textsuperscript{−10}; validation OR 0.18, 95\% CI 0.08--0.34, \emph{q} = 9.9 × 10\textsuperscript{−8}). The ε2-tagging allele rs7412\_T moved in the opposite direction in both cohorts (H5; discovery OR 2.14, 95\% CI 1.05--4.47, \emph{q} = 0.087; validation OR 2.38, 95\% CI 1.08--5.39, \emph{q} = 0.065) but did not survive correction in either cohort (\emph{q} \textgreater{} 0.05). With ε2 allele count from the \emph{APOE} genotype, the positive association survived correction in the validation cohort (OR 3.09, 95\% CI 1.37--7.28, \emph{q} = 0.021) but not in discovery (OR 2.01, 95\% CI 1.01--4.09, \emph{q} = 0.095). Because the model never saw genotype, this replicated negative association with ε4 indicates that the data-driven subgroups track established AD biology (Corder et al., 1993; Farrer et al., 1997).

Positive associations of \emph{APOE} ε4 with the pathology-bearing subgroups replicated only partially. In the late-tau subgroup (discovery S2/validation S4; H3), the positive association of rs429358\_C was significant in validation (OR 1.89, 95\% CI 1.13--3.17, \emph{q} = 0.039) and directionally consistent but not significant in discovery (OR 1.92, 95\% CI 1.02--3.58, \emph{q} = 0.087). With ε4 allele count from the \emph{APOE} genotype, the association was in the same direction but did not survive correction in either cohort (validation OR 1.76, 95\% CI 1.08--2.89, \emph{q} = 0.062; discovery OR 1.87, 95\% CI 1.03--3.38, \emph{q} = 0.078). In the occipital-biased subgroup (discovery S4/validation S1; H6), the positive association of rs429358\_C was significant in discovery (OR 3.23, 95\% CI 1.88--5.69, \emph{q} = 8.4 × 10\textsuperscript{−5}) and directionally consistent but not significant in validation (OR 1.65, 95\% CI 0.99--2.76, \emph{q} = 0.084). With ε4 allele count from the \emph{APOE} genotype, the association was significant in both cohorts (discovery OR 3.98, 95\% CI 2.34--7.02, \emph{q} = 6.8 × 10\textsuperscript{−7}; validation OR 1.91, 95\% CI 1.17--3.15, \emph{q} = 0.026). For the amyloid-dominant subgroup, the negative association of rs5848\_T (GRN) was significant in validation (H1; OR 0.46, 95\% CI 0.23--0.82, \emph{q} = 0.031) and null in discovery (OR 0.80, 95\% CI 0.47--1.32, \emph{q} = 0.41). Higher dosage of rs1990622\_G (TMEM106B) in the occipital-biased subgroup (H7) and lower dosage of rs7767350\_T in the same subgroup (H8) were directionally consistent in both cohorts but significant in neither. The frontal-predominant subgroup was reproduced in trajectory shape without any SNP in this panel showing a reproducible top-ranked signal.

\subsection{SNP differences between occipital- and frontal-biased subgroups in the discovery cohort}

The SNP rs7767350\_T had the highest relative dosage in discovery S5 (frontal-predominant) and among the lowest in S4 (occipital-biased), but its higher dosage in S5 was not shared by validation S5, and the subtype-versus-rest test of its lower dosage in S4 was not significant (H8). At the subject level, S4 and S5 cases separated on frontal versus occipital NFT density (Fig.~6A). Because the heatmap suggested a broader reciprocal pattern between S4 and S5, we compared the two subgroups directly across all 19 SNPs (Fig.~6B). In the screen, two SNPs had higher dosage in the frontal-predominant subgroup at nominal or near-nominal significance, rs7767350\_T (S4 minus S5 difference −0.257, 95\% CI −0.504 to −0.001; \emph{p} = 0.0392) and rs12590654\_A (−0.313, −0.609 to −0.017; \emph{p} = 0.0538), and two showed a trend toward higher dosage in the occipital-biased subgroup, rs7384878\_C (+0.260, −0.017 to +0.528; \emph{p} = 0.0667) and rs429358\_C (+0.249, −0.026 to +0.517; \emph{p} = 0.0671). These four SNPs were carried forward as candidates. In the age- and sex-adjusted logistic model (Table 4A), the S4-versus-S5 ORs per allele were 0.48 for rs7767350\_T (\emph{p} = 0.053), 0.46 for rs12590654\_A (\emph{p} = 0.024), 1.58 for rs7384878\_C (\emph{p} = 0.21) and 3.16 for rs429358\_C (\emph{p} = 0.0049); after Bonferroni correction for four SNPs, only rs429358\_C remained significant (corrected \emph{p} = 0.020). With ε4 allele count from the \emph{APOE} genotype, the S4--S5 association was stronger (OR 5.99, 95\% CI 2.27--19.52; \emph{p} = 9.5 × 10\textsuperscript{−5}).

\begin{figure}[!p]
\centering
\includegraphics[width=0.62\textwidth,height=0.70\textheight,keepaspectratio]{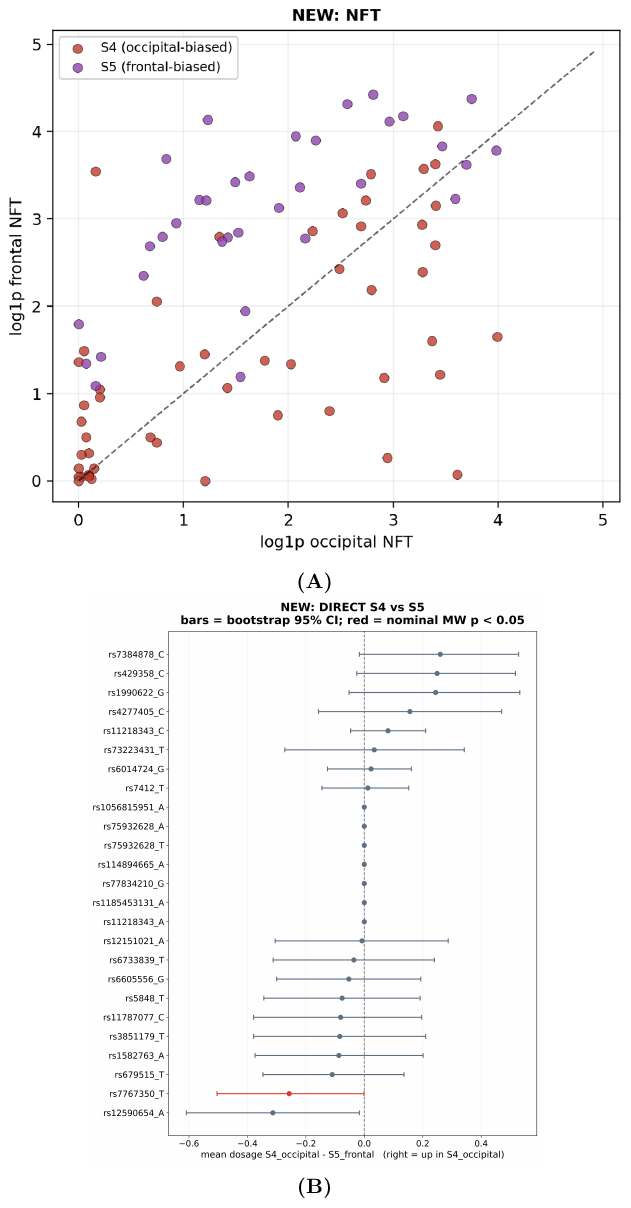}
\setcounter{figure}{6}\addtocounter{figure}{-1}
\caption{Discovery-cohort frontal--occipital contrast. (A) Subject-level frontal- versus occipital-region NFT density for subjects assigned to the occipital-biased (S4, \emph{n} = 50) and frontal-predominant (S5, \emph{n} = 34) subtypes; the dashed line marks equal frontal and occipital density. (B) Direct S4-versus-S5 mean-dosage difference for all 19 SNPs with bootstrap 95\% confidence intervals; red marks nominal two-sided Mann--Whitney \emph{p} \textless{} 0.05. Positive values indicate higher dosage in S4 (occipital); negative values indicate higher dosage in S5 (frontal).}
\label{fig:6}
\end{figure}

\subsection{Independent replication in pathology-defined frontal- and occipital-biased ADNC cases}

Of the 241 validation autopsies, 182 met CERAD B/C and Braak NFT stages ≥ III and had both frontal and occipital NFT counts; 173 of these were among the 226 modeled subjects. Classification by regional NFT counts alone yielded 115 frontal-biased and 54 occipital-biased cases; 13 ties were excluded. These cases showed the same qualitative frontal--occipital separation that prompted the analysis in the discovery cohort (Fig.~7A).

\begin{figure}[!p]
\centering
\includegraphics[width=0.85\textwidth,height=0.70\textheight,keepaspectratio]{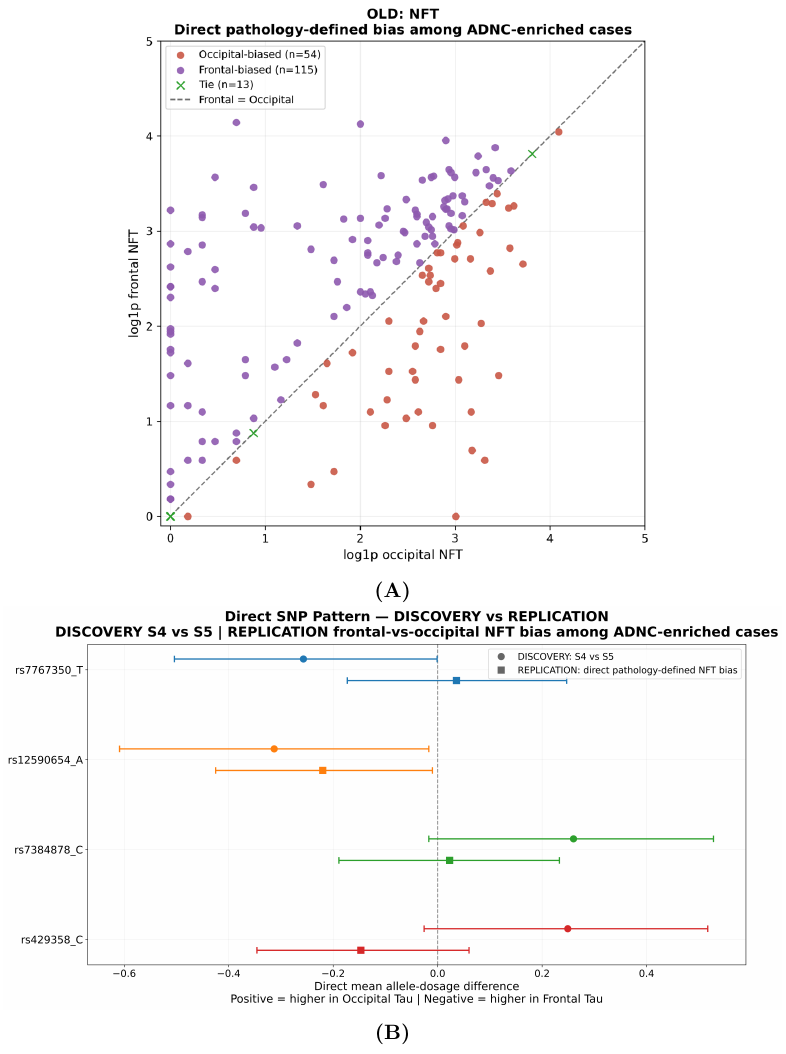}
\setcounter{figure}{7}\addtocounter{figure}{-1}
\caption{Independent, pathology-defined replication in the validation cohort. (A) Subject-level frontal- versus occipital-region NFT among ADNC cases (CERAD B/C and Braak ≥ III; \emph{n} = 182), classified directly from pathology without the model; the dashed line marks equal values and ties (\emph{n} = 13) are shown separately. (B) Effect of each candidate SNP in the discovery-cohort S4-versus-S5 contrast (circles) and in the validation-cohort occipital- versus frontal-biased contrast (squares), with bootstrap 95\% confidence intervals. Positive values indicate higher allele dosage in occipital-biased cases; negative values, in frontal-biased cases. Mean-dosage differences are shown; odds ratios from Firth logistic regression are given in Table 4.}
\label{fig:7}
\end{figure}

The four SNP candidates behaved differently in this independent comparison (Table~4B; Fig.~7B). Two showed results that were directionally concordant with the discovery cohort. The rs12590654\_A dosage was again higher in frontal-biased cases (occipital- versus frontal-biased OR 0.57, 95\% CI 0.33--0.97 per A allele; \emph{p} = 0.037), with an effect similar to discovery (OR 0.46), although this did not survive Bonferroni correction for four SNPs in the validation cohort alone (corrected \emph{p} = 0.15). rs7384878\_C showed a genotype-distribution difference between frontal- and occipital-biased cases that survived correction in the validation cohort alone (2-df genotypic \emph{p} = 4.7 × 10\textsuperscript{−4}; Bonferroni-corrected \emph{p} = 0.0019); its mean dosage was slightly higher in occipital-biased cases, the same direction as in discovery, but there was no additive allele effect (OR 1.04, 95\% CI 0.60--1.80; \emph{p} = 0.89). This pattern indicates that the groups differed in the distribution of genotypes rather than in additive allele dosage. The other two candidates did not replicate. rs7767350\_T, which originally motivated the comparison, showed no difference and an opposite sign (OR 1.09, 95\% CI 0.65--1.79; \emph{p} = 0.75). rs429358\_C (the \emph{APOE} ε4-defining allele) reversed direction, with non-significantly higher dosage in frontal-biased cases (OR 0.78, 95\% CI 0.45--1.32; \emph{p} = 0.36); ε4 allele count from the \emph{APOE} genotype gave the same result (OR 0.84, 95\% CI 0.51--1.39; \emph{p} = 0.50).

\begingroup\footnotesize
\noindent\textbf{Table 4.} Discovery-cohort (model-based S4-vs-S5) and replication-cohort (pathology-defined occipital-vs-frontal) effect, direction, and significance for the four candidate SNPs, before pooling the two cohorts. ORs are from Firth logistic regression; \emph{p}-values are corrected for four SNPs by Bonferroni correction.

\textbf{(A) Discovery cohort, model-based S4-vs-S5 contrast.}

\begin{longtable}[]{@{}
  >{\raggedright\arraybackslash}p{(\columnwidth - 14\tabcolsep) * \real{0.1474}}
  >{\raggedright\arraybackslash}p{(\columnwidth - 14\tabcolsep) * \real{0.1229}}
  >{\raggedright\arraybackslash}p{(\columnwidth - 14\tabcolsep) * \real{0.1763}}
  >{\raggedright\arraybackslash}p{(\columnwidth - 14\tabcolsep) * \real{0.0962}}
  >{\raggedright\arraybackslash}p{(\columnwidth - 14\tabcolsep) * \real{0.1015}}
  >{\raggedright\arraybackslash}p{(\columnwidth - 14\tabcolsep) * \real{0.1015}}
  >{\raggedright\arraybackslash}p{(\columnwidth - 14\tabcolsep) * \real{0.1175}}
  >{\raggedright\arraybackslash}p{(\columnwidth - 14\tabcolsep) * \real{0.1368}}@{}}
\toprule\noalign{}
\begin{minipage}[b]{\linewidth}\raggedright
SNP
\end{minipage} & \begin{minipage}[b]{\linewidth}\raggedright
Δ dosage (S4−S5)
\end{minipage} & \begin{minipage}[b]{\linewidth}\raggedright
OR (95\% CI)
\end{minipage} & \begin{minipage}[b]{\linewidth}\raggedright
\emph{p}
\end{minipage} & \begin{minipage}[b]{\linewidth}\raggedright
Bonf. \emph{p}
\end{minipage} & \begin{minipage}[b]{\linewidth}\raggedright
2-df \emph{p}
\end{minipage} & \begin{minipage}[b]{\linewidth}\raggedright
Bonf. 2-df \emph{p}
\end{minipage} & \begin{minipage}[b]{\linewidth}\raggedright
MW \emph{p} (screen)
\end{minipage} \\
\midrule\noalign{}
\endhead
\bottomrule\noalign{}
\endlastfoot
rs7767350\_T & −0.257 & 0.48 (0.22--1.01) & 0.053 & 0.21 & 0.070 & 0.28 & 0.039 \\
rs12590654\_A & −0.313 & 0.46 (0.22--0.90) & 0.024 & 0.095 & 0.022 & 0.087 & 0.054 \\
rs7384878\_C & +0.260 & 1.58 (0.77--3.36) & 0.21 & 0.85 & 0.18 & 0.71 & 0.067 \\
rs429358\_C & +0.249 & 3.16 (1.39--8.10) & 0.0049 & 0.020 & 0.0076 & 0.030 & 0.067 \\
\end{longtable}

\textbf{(B) Replication cohort, pathology-defined occipital-vs-frontal contrast.}

\begin{longtable}[]{@{}
  >{\raggedright\arraybackslash}p{(\columnwidth - 14\tabcolsep) * \real{0.1474}}
  >{\raggedright\arraybackslash}p{(\columnwidth - 14\tabcolsep) * \real{0.1229}}
  >{\raggedright\arraybackslash}p{(\columnwidth - 14\tabcolsep) * \real{0.1763}}
  >{\raggedright\arraybackslash}p{(\columnwidth - 14\tabcolsep) * \real{0.0962}}
  >{\raggedright\arraybackslash}p{(\columnwidth - 14\tabcolsep) * \real{0.1015}}
  >{\raggedright\arraybackslash}p{(\columnwidth - 14\tabcolsep) * \real{0.1015}}
  >{\raggedright\arraybackslash}p{(\columnwidth - 14\tabcolsep) * \real{0.1175}}
  >{\raggedright\arraybackslash}p{(\columnwidth - 14\tabcolsep) * \real{0.1368}}@{}}
\toprule\noalign{}
\begin{minipage}[b]{\linewidth}\raggedright
SNP
\end{minipage} & \begin{minipage}[b]{\linewidth}\raggedright
Δ dosage (Occ.−Front.)
\end{minipage} & \begin{minipage}[b]{\linewidth}\raggedright
OR (95\% CI)
\end{minipage} & \begin{minipage}[b]{\linewidth}\raggedright
\emph{p}
\end{minipage} & \begin{minipage}[b]{\linewidth}\raggedright
Bonf. \emph{p}
\end{minipage} & \begin{minipage}[b]{\linewidth}\raggedright
2-df \emph{p}
\end{minipage} & \begin{minipage}[b]{\linewidth}\raggedright
Bonf. 2-df \emph{p}
\end{minipage} & \begin{minipage}[b]{\linewidth}\raggedright
Same as discovery?
\end{minipage} \\
\midrule\noalign{}
\endhead
\bottomrule\noalign{}
\endlastfoot
rs7767350\_T & +0.036 & 1.09 (0.65--1.79) & 0.75 & 1.00 & 0.20 & 0.80 & No \\
rs12590654\_A & −0.220 & 0.57 (0.33--0.97) & 0.037 & 0.15 & 0.016 & 0.063 & Yes \\
rs7384878\_C & +0.023 & 1.04 (0.60--1.80) & 0.89 & 1.00 & 4.7~×~10\textsuperscript{−4} & 0.0019 & Yes \\
rs429358\_C & −0.147 & 0.78 (0.45--1.32) & 0.36 & 1.00 & 0.11 & 0.42 & No \\
\end{longtable}

Discovery: S4 (occipital-biased, \emph{n} = 50) versus S5 (frontal-predominant, \emph{n} = 34), adjusted for age at death and sex. Replication: occipital-biased (\emph{n} = 54) versus frontal-biased (\emph{n} = 115) ADNC cases, adjusted for age at death, sex and Braak NFT stage. OR, odds ratio per copy of the effect allele for occipital- versus frontal-biased membership (Firth penalized logistic regression; 95\% profile-likelihood CI); OR \textgreater{} 1 indicates higher dosage in the occipital-biased group. Δ dosage, difference in mean allele dosage. Bonf., Bonferroni-corrected for four SNPs. 2-df, genotypic test. MW, two-sided Mann--Whitney \emph{p} of the discovery screen that nominated the candidates (Section 2.7).
\endgroup

\subsection{Pooled analysis}

Pooling the 84 discovery S4/S5 subjects with the 169 classified validation cases gave 253 subjects with either occipital- or frontal-biased patterns (104 occipital-biased, 149 frontal-biased; Table~5). Adjusting for cohort, rs12590654\_A dosage was lower in occipital-biased than frontal-biased cases (OR 0.52, 95\% CI 0.33--0.79; \emph{p} = 0.0020, Bonferroni-corrected \emph{p} = 0.0081). rs7384878\_C showed a genotype-distribution difference (2-df \emph{p} = 0.0029, Bonferroni-corrected \emph{p} = 0.011) without an additive effect (OR 1.22, 95\% CI 0.79--1.89; \emph{p} = 0.38). rs7767350\_T (OR 0.83, 95\% CI 0.54--1.27; \emph{p} = 0.39) and rs429358\_C (OR 1.22, 95\% CI 0.80--1.87; \emph{p} = 0.36) were not associated, nor was ε4 allele count from the APOE genotype (OR 1.39, 95\% CI 0.92--2.11; \emph{p} = 0.12). Because the discovery subjects also contributed to selecting these four SNPs, the pooled estimates are expected to be inflated relative to an independent sample; the validation-only results reported above are the independent test.

\begingroup\footnotesize
\noindent\textbf{Table 5.} Combined discovery-plus-validation frontal/occipital SNP association (\emph{n}\textsubscript{occipital} = 104, \emph{n}\textsubscript{frontal} = 149). ORs are from Firth logistic regression adjusted for age at death, sex and cohort, with Bonferroni correction for four SNPs.

\textbf{(A) Sample sizes and mean dosages.}

\begin{longtable}[]{@{}
  >{\raggedright\arraybackslash}p{(\columnwidth - 10\tabcolsep) * \real{0.1816}}
  >{\raggedright\arraybackslash}p{(\columnwidth - 10\tabcolsep) * \real{0.1068}}
  >{\raggedright\arraybackslash}p{(\columnwidth - 10\tabcolsep) * \real{0.1068}}
  >{\raggedright\arraybackslash}p{(\columnwidth - 10\tabcolsep) * \real{0.2030}}
  >{\raggedright\arraybackslash}p{(\columnwidth - 10\tabcolsep) * \real{0.2030}}
  >{\raggedright\arraybackslash}p{(\columnwidth - 10\tabcolsep) * \real{0.1987}}@{}}
\toprule\noalign{}
\begin{minipage}[b]{\linewidth}\raggedright
SNP
\end{minipage} & \begin{minipage}[b]{\linewidth}\raggedright
\emph{n}\textsubscript{occ}
\end{minipage} & \begin{minipage}[b]{\linewidth}\raggedright
\emph{n}\textsubscript{front}
\end{minipage} & \begin{minipage}[b]{\linewidth}\raggedright
Mean dosage (Occ.)
\end{minipage} & \begin{minipage}[b]{\linewidth}\raggedright
Mean dosage (Front.)
\end{minipage} & \begin{minipage}[b]{\linewidth}\raggedright
Δ dosage (Occ.−Front.)
\end{minipage} \\
\midrule\noalign{}
\endhead
\bottomrule\noalign{}
\endlastfoot
rs7767350\_T & 104 & 149 & 0.510 & 0.584 & −0.074 \\
rs12590654\_A & 104 & 149 & 0.462 & 0.664 & −0.203 \\
rs7384878\_C & 104 & 149 & 0.712 & 0.611 & +0.101 \\
rs429358\_C & 104 & 149 & 0.654 & 0.678 & −0.024 \\
\end{longtable}

\textbf{(B) Association tests, adjusted for cohort and corrected for four comparisons.}

\begin{longtable}[]{@{}
  >{\raggedright\arraybackslash}p{(\columnwidth - 10\tabcolsep) * \real{0.1816}}
  >{\raggedright\arraybackslash}p{(\columnwidth - 10\tabcolsep) * \real{0.2244}}
  >{\raggedright\arraybackslash}p{(\columnwidth - 10\tabcolsep) * \real{0.1389}}
  >{\raggedright\arraybackslash}p{(\columnwidth - 10\tabcolsep) * \real{0.1496}}
  >{\raggedright\arraybackslash}p{(\columnwidth - 10\tabcolsep) * \real{0.1496}}
  >{\raggedright\arraybackslash}p{(\columnwidth - 10\tabcolsep) * \real{0.1560}}@{}}
\toprule\noalign{}
\begin{minipage}[b]{\linewidth}\raggedright
SNP
\end{minipage} & \begin{minipage}[b]{\linewidth}\raggedright
OR (95\% CI)
\end{minipage} & \begin{minipage}[b]{\linewidth}\raggedright
\emph{p}
\end{minipage} & \begin{minipage}[b]{\linewidth}\raggedright
Bonf. \emph{p}
\end{minipage} & \begin{minipage}[b]{\linewidth}\raggedright
2-df \emph{p}
\end{minipage} & \begin{minipage}[b]{\linewidth}\raggedright
Bonf. 2-df \emph{p}
\end{minipage} \\
\midrule\noalign{}
\endhead
\bottomrule\noalign{}
\endlastfoot
rs7767350\_T & 0.83 (0.54--1.27) & 0.39 & 1.00 & 0.090 & 0.36 \\
rs12590654\_A & 0.52 (0.33--0.79) & 0.0020 & 0.0081 & 0.0012 & 0.0047 \\
rs7384878\_C & 1.22 (0.79--1.89) & 0.38 & 1.00 & 0.0029 & 0.011 \\
rs429358\_C & 1.22 (0.80--1.87) & 0.36 & 1.00 & 0.054 & 0.22 \\
\end{longtable}

Pooled sample: discovery S4 (\emph{n} = 50) and S5 (\emph{n} = 34) with validation occipital-biased (\emph{n} = 54) and frontal-biased (\emph{n} = 115) ADNC cases. OR, odds ratio per copy of the effect allele for occipital- versus frontal-biased membership (Firth penalized logistic regression adjusted for age at death, sex and cohort). Bonf., Bonferroni-corrected for four SNPs; 2-df, genotypic test. Because discovery subjects contributed to candidate selection, pooled results are not independent of discovery.
\endgroup

\section{Discussion}

Using continuous regional digital neuropathology and an unsupervised model given no genetic or clinical information, we identified five neuropathological subgroups of the UK-ADRC autopsy series and found that a broadly similar five-subgroup structure emerged independently in a second cohort scored with a different protocol. Two of the subgroups had differential frontal- or occipital-biased neocortical NFT distributions that were not mirrored by Aβ plaque distributions. A direct genetic comparison of these two subgroups in the discovery cohort nominated four candidate SNPs, which were then tested in the validation cohort among ADNC cases classified as frontal- or occipital-biased purely from NFT counts. Two candidates, rs7384878\_C and rs12590654\_A, gave concordant evidence in that independent comparison, although with different strength, and two, rs7767350\_T and \emph{APOE} ε4, did not. Together, these observations support the hypothesis that common genetic variation is associated with where neocortical tau pathology accumulates in AD, and they nominate specific loci for testing in larger series.

\subsection{Regional heterogeneity of tau pathology}

The five subgroups map onto recognizable axes of ADNC heterogeneity: no/low overall burden (a large low-pathology group), the relative contributions of amyloid and tau (an amyloid-dominant group), and the regional distribution of neocortical tau (late-tau, occipital-biased and frontal-predominant groups). Earlier autopsy subtyping distinguished hippocampal-sparing from limbic-predominant AD by the ratio of hippocampal to cortical NFT (Murray et al., 2011). By contrast, our results point to a second, intra-neocortical axis, along which some cases accumulate tau preferentially in frontal and others in occipital cortex. The occipital-biased group is reminiscent of the posterior pattern of tau spread described by tau PET (Vogel et al., 2021) and of the occipitoparietal NFT predominance of posterior cortical atrophy (Tang-Wai et al., 2004), and the frontal-predominant group raises the question of a relationship to the frontal-type presentations of AD, such as the behavioural/dysexecutive variant (Ossenkoppele et al., 2015). We did not examine clinical phenotypes in this study, and whether the two subgroups differ in clinical presentation remains to be tested. However, prior studies have underscored that the cortical distribution of pathology (or imaging abnormalities) is reflected by variability in cognitive manifestations (Lam et al., 2013; Latimer et al., 2026; Scheltens et al., 2017). Two features deserve note with regard to the biological interpretation of the frontal--occipital axis described in the current study: the neocortical variance in ADNC pathology was a feature of NFT and not Aβ distribution, consistent with tau pathology being the lesion that tracks with neurodegeneration and symptoms (Nelson et al., 2012), and the main findings were reproduced both in independently fitted models and in a pathology-only classification of a second cohort.

A broadly similar subgroup structure (five subgroups, clustered primarily by NFT distribution patterns) emerged under two pathologic quantification protocols, although the correspondence between cohorts was not one-to-one for every subgroup (Section 3.2); this is an observation that has implications for data interpretation. Digitally counted lesion density and manual lesion counts differ in units, sensitivity and sources of error, so a pattern produced by the image-analysis pipeline alone would not necessarily be expected to reappear in manual counts. That five-subgroup solutions fitted separately in each cohort had matching regional profiles and broadly similar group sizes suggests that the subgroups reflect, at least in part, the underlying biologic pathology rather than the measurement process.

\subsection{\emph{APOE}}

A negative association of APOE ε4 with the low-pathology subgroup was observed, as expected, in both cohorts. This is not a new finding, but because the model never had access to genotype it provides an internal check that the data-driven subgroups are aligned with the strongest known determinant of ADNC severity (Corder et al., 1993; Farrer et al., 1997). Positive associations of \emph{APOE} ε4 with the pathology-bearing subgroups were more variable. With rs429358\_C, it was significant in one cohort and only directional in the other for both the late-tau and the occipital-biased pairs. The occipital-biased pair was significantly associated with \emph{APOE} ε4 allele counts in both cohorts, whereas the late-tau pair was in the same direction but not significant after correction in either cohort.

\emph{APOE} ε4 was positively associated with the discovery occipital-biased subgroup relative to all other subjects, yet it did not distinguish occipital- from frontal-biased ADNC cases in the validation cohort. One explanation consistent with these data is that this positive association of \emph{APOE} ε4 with the occipital-biased subgroup reflects its greater overall pathology relative to the cohort, which includes a large low-pathology group, rather than its regional pattern. The validation comparison was restricted to cases with substantial ADNC, which removes much of the severity-related \emph{APOE} difference, and ε4 dosage remained unassociated with frontal--occipital bias after further adjustment for age, sex and Braak NFT stage.

\subsection{Candidate modifiers of neocortical NFT distribution}

The SNP rs12590654\_A showed the most consistent effect direction between cohorts: there was higher allele dosage in frontal-biased cases in the discovery subgroups, in the independent pathology-defined validation comparison, and in the cohort-adjusted pooled analysis, with similar effect sizes in each. Its validation-only result was nominal (\emph{p} = 0.037) and did not survive Bonferroni correction for four SNPs. By contrast, rs7384878\_C provided the most independent evidence, because its genotype-distribution difference survived Bonferroni correction in the validation cohort alone, without any contribution from the discovery data used to select it. However, its mean dosage differed little between frontal- and occipital-biased groups, so the association reflects the distribution of genotypes rather than an additive allele effect.

Both variants reside in the human genome at established AD risk loci identified by GWAS and meta-analyses (Bellenguez et al., 2022): rs12590654 is within \emph{SLC24A4} on chromosome 14q32, and rs7384878 is near \emph{SPDYE3} and \emph{PILRB} on chromosome 7q22, a gene-dense region that also contains \emph{PILRA} and \emph{ZCWPW1}. In terms of association with pathology-based subgroups in the current study, rs7767350, which did not replicate, is the lead variant at \emph{CD2AP}. By contrast, rs7767350\_T showed no association and an opposite sign in the validation cohort. As such, the most striking signal in our discovery data did not replicate.

Previous autopsy studies have shown that AD risk variants can act through specific neuropathologies, some of them distinct from ADNC (Katsumata et al., 2022). Our observations extend this approach from \emph{the question ``which pathology is present?'' to ``where does tau pathology accumulate?''}. Neither rs12590654 nor rs7384878 has an established role in the regional distribution of ADNC lesions, and both should be regarded as candidate associations.

To our knowledge, an association between common AD-associated variants and frontal- versus occipital-biased neocortical NFT distribution has not previously been tested in autopsy data. If confirmed, such associations would imply that genetic risk factors influence not only whether AD neuropathology develops but also its regional expression, with potential relevance to atypical clinical presentations, to the interpretation of regional tau imaging, and to the stratification of participants in trials of tau-directed therapies.

\subsection{Methodological considerations}

The modeling approach was chosen to suit continuous, correlated regional neuropathology measures. Representing each subgroup as continuous monotone trajectories, rather than as a sequence of discrete threshold events, retains the magnitude of regional differences, which is what distinguishes the frontal- and occipital-biased subgroups. On the same discovery cohort and 14 measures, the event-based pySuStaIn implementation (Aksman et al., 2021) assigned all 259 subjects to a single subtype under maximum-posterior assignment at both \emph{K} = 5 and \emph{K} = 10, whereas CONTINUUM produced five populated subgroups (44, 34, 97, 50 and 34 subjects). In the validation cohort, pySuStaIn assignments nearly collapsed: 218 of 226 subjects (96.5\%) were in one subtype at K = 5, and the remaining subtypes held 0--4 subjects each (Supplementary Methods S9; Supplementary Figs. S4--S5). A likely contributor is the large fraction of values at the control-anchored floor (29.0\% of discovery and 16.0\% of validation entries), which an event-based model explains with few threshold crossings and a single event ordering; in addition, the frontal- and occipital-biased subgroups differ mainly in the magnitude of regional burden rather than in the order in which regions become abnormal. On the same computing system, a single CONTINUUM fit at \emph{K} = 5 took less than 10 minutes, compared with approximately 2.5--3 hours for pySuStaIn up to \emph{K} = 5 (25 start points, 100,000 MCMC iterations), and the complete model-selection workflow took approximately 2 hours compared with more than 15 hours. These comparisons are specific to these data and settings and do not imply general superiority of either method. The central biological result, however, does not depend on the model: the replication cohort cases were classified by a simple, transparent rule applied to regional NFT counts.

\subsection{Limitations}

Several limitations apply to this study. First, the cohorts are of moderate size and from a single center, so the replication is across non-overlapping cohorts and quantification protocols but not across institutions, and the frontal--occipital comparison involved groupings with 84 discovery and 169 validation cases. As such, the statistical power to detect modest genetic effects was limited, and the four-SNP replication family was particularly small. Second, discovery and validation groups were defined differently: by model assignment in all discovery subjects, and by a pathological rule among ADNC cases in the validation cohort. Because the validation groups were defined from pathology alone, the replication does not depend on the model, but this asymmetry also means that the discovery and validation steps differed in important ways. For example, the occipital-biased cases formed the larger group in discovery and the smaller group in validation. Third, the pooled analysis includes the discovery subjects used to select the candidates and is therefore not an independent test. Fourth, the genetic tests were adjusted for age at death and sex (and Braak NFT stage in the validation replication) but not for genetic ancestry; the validation cohort was 97\% White. Fifth, the \emph{z}-score transformation sets values below the control median to zero: 29.0\% of entries in the discovery cohort and 16.0\% in the validation cohort were at this floor, which concentrates subjects with null pathology at identical values and contributes to the large low-pathology subgroup in both cohorts. A soft floor, or a location parameter at a low control percentile rather than the median, could reveal finer structure within that group at the cost of greater sensitivity to noise. Sixth, co-pathologies such as LATE-NC (Nelson et al., 2019, 2022), Lewy body disease and vascular pathology were not modeled and could influence regional patterns. Seventh, the data are cross-sectional, so model stage is an inferred severity axis rather than observed changes over time. Finally, the 19-SNP candidate panel samples an incomplete portion of AD/ADNC genetic risk and does not permit genome-wide discovery.

\subsection{Future directions}

The findings define specific, testable hypotheses. Specifically, frontal- versus occipital-biased ADNC cases should differ in rs12590654 and rs7384878 genotype frequencies. Larger multicenter series, such as those assembled from community-based studies (Nelson et al., 2022), would allow adjustment for co-pathology and ancestry, genome-wide analysis of regional NFT ratios as quantitative traits, and integration with clinical phenotypes, regional tau PET, etc.

\section{Conclusions}

Unsupervised analyses of regionally and quantitatively measured neuropathology revealed broadly reproducible subgroups of ADNC, including subgroups with frontal- and occipital-biased neocortical NFT distributions that were not mirrored by amyloid plaque distribution patterns. Candidate SNPs for differentiating the pathologic subgroups were tested in an independent cohort. Among these, the SNPs rs7384878 and rs12590654 gave concordant evidence. These results support the hypothesis that common genetic variation helps shape the regional distribution of tau pathology in AD and candidate loci were nominated for replication in larger autopsy series.

\section*{CRediT authorship contribution statement}

\textbf{Lakmali Nadeesha Kumari Rathukohe Mudiyanselage:} Conceptualization, Methodology, Software, Formal analysis, Investigation, Visualization, Writing -- original draft. \textbf{Jiangyue Zhu:} Validation, Formal analysis, Software. \textbf{Yuriko Katsumata:} Data curation, Resources, Writing -- review \& editing. \textbf{David W. Fardo:} Data curation, Resources, Writing -- review \& editing. \textbf{Ryan K. Shahidehpour:} Investigation, Data curation, Methodology, Writing -- review \& editing\textbf{.} \textbf{Sen-Ching S. Cheung:} Supervision, Methodology, Funding acquisition, Writing -- review \& editing\textbf{. Peter T. Nelson:} Conceptualization, Resources, Supervision, Writing -- review \& editing.

\section*{Declaration of competing interest}

The authors declare that they have no known competing financial interests or personal relationships that could have appeared to influence the work reported in this paper.

\section*{Ethics statement}

All autopsies were performed with informed consent from participants or their legal representatives under protocols approved by the University of Kentucky Institutional Review Board (IRB \#44009).

\section*{Funding}

The work was supported by NIH grants P30 AG072946 and U24 NS133945. We are grateful to the research participants, clinicians, and staff for making this work possible.

\section*{Data availability}

The de-identified regional neuropathology and genotype data analyzed in this study are available from the University of Kentucky Alzheimer's Disease Research Center upon reasonable request and subject to a data use agreement.

\section*{Code availability}

The code used in this study, including the CONTINUUM subtype-and-stage model, is available at \url{https://github.com/lakmali240/continuum}.

\section*{Acknowledgements}

We thank the research volunteers and their families for their participation and brain donation, and the UK-ADRC clinical, neuropathology and data management staff.

The National Institutes of Health, National Institute on Aging (NIH-NIA) supported this work through the following grants: ADGC, U01 AG032984, RC2 AG036528; Samples from the National Cell Repository for Alzheimer's Disease (NCRAD), which receives government support under a cooperative agreement grant (U24 AG21886) awarded by the National Institute on Aging (NIA), were used in this study.

We thank contributors who collected samples used in this study, as well as patients and their families, whose help and participation made this work possible; Data for this study were prepared, archived, and distributed by the National Institute on Aging Alzheimer's Disease Data Storage Site (NIAGADS) at the University of Pennsylvania (U24-AG041689-01); NACC, U01 AG016976; NIA LOAD, U24 AG026395, R01AG041797; Banner Sun Health Research Institute P30 AG019610; Boston University, P30 AG013846, U01 AG10483, R01 CA129769, R01 MH080295, R01 AG017173, R01 AG025259, R01AG33193; Columbia University, P50 AG008702, R37 AG015473; Duke University, P30 AG028377, AG05128; Emory University, AG025688; Group Health Research Institute, UO1 AG006781, UO1 HG004610, UO1 HG006375; Indiana University, P30 AG10133; Johns Hopkins University, P50 AG005146, R01 AG020688; Massachusetts General Hospital, P50 AG005134; Mayo Clinic, P50 AG016574; Mount Sinai School of Medicine, P50 AG005138, P01 AG002219; New York University, P30 AG08051, UL1 RR029893, 5R01AG012101, 5R01AG022374, 5R01AG013616, 1RC2AG036502, 1R01AG035137; Northwestern University, P30 AG013854; Oregon Health \& Science University, P30 AG008017, R01 AG026916; Rush University, P30 AG010161, R01 AG019085, R01 AG15819, R01 AG17917, R01 AG30146; TGen, R01 NS059873; University of Alabama at Birmingham, P50 AG016582; University of Arizona, R01 AG031581; University of California, Davis, P30 AG010129; University of California, Irvine, P50 AG016573; University of California, Los Angeles, P50 AG016570; University of California, San Diego, P50 AG005131; University of California, San Francisco, P50 AG023501, P01 AG019724; University of Kentucky, P30 AG028383, AG05144; University of Michigan, P50 AG008671; University of Pennsylvania, P30 AG010124; University of Pittsburgh, P50 AG005133, AG030653, AG041718, AG07562, AG02365; University of Southern California, P50 AG005142; University of Texas Southwestern, P30 AG012300; University of Miami, R01 AG027944, AG010491, AG027944, AG021547, AG019757; University of Washington, P50 AG005136; University of Wisconsin, P50 AG033514; Vanderbilt University, R01 AG019085; and Washington University, P50 AG005681, P01 AG03991.

The Kathleen Price Bryan Brain Bank at Duke University Medical Center is funded by NINDS grant \# NS39764, NIMH MH60451 and by Glaxo Smith Kline. Genotyping of the TGEN2 cohort was supported by Kronos Science. The TGen series was also funded by NIA grant AG041232 to AJM and MJH, The Banner Alzheimer's Foundation, The Johnnie B. Byrd Sr. Alzheimer's Institute, the Medical Research Council, and the state of Arizona and also includes samples from the following sites: Newcastle Brain Tissue Resource (funding via the Medical Research Council, local NHS trusts and Newcastle University), MRC London Brain Bank for Neurodegenerative Diseases (funding via the Medical Research Council),South West Dementia Brain Bank (funding via numerous sources including the Higher Education Funding Council for England (HEFCE), Alzheimer's Research Trust (ART), BRACE as well as North Bristol NHS Trust Research and Innovation Department and DeNDRoN), The Netherlands Brain Bank (funding via numerous sources including Stichting MS Research, Brain Net Europe, Hersenstichting Nederland Breinbrekend Werk, International Parkinson Fonds, Internationale Stiching Alzheimer Onderzoek), Institut de Neuropatologia, Servei Anatomia Patologica, Universitat de Barcelona.

ADNI data collection and sharing was funded by the National Institutes of Health Grant U01 AG024904 and Department of Defense award number W81XWH-12-2-0012. ADNI is funded by the National Institute on Aging, the National Institute of Biomedical Imaging and Bioengineering, and through generous contributions from the following: AbbVie, Alzheimer's Association; Alzheimer's Drug Discovery Foundation; Araclon Biotech; BioClinica, Inc.; Biogen; Bristol-Myers Squibb Company; CereSpir, Inc.; Eisai Inc.; Elan Pharmaceuticals, Inc.; Eli Lilly and Company; EuroImmun; F. Hoffmann-La Roche Ltd and its affiliated company Genentech, Inc.; Fujirebio; GE Healthcare; IXICO Ltd.; Janssen Alzheimer Immunotherapy Research \& Development, LLC.; Johnson \& Johnson Pharmaceutical Research \& Development LLC.; Lumosity; Lundbeck; Merck \& Co., Inc.; Meso Scale Diagnostics, LLC.; NeuroRx Research; Neurotrack Technologies; Novartis Pharmaceuticals Corporation; Pfizer Inc.; Piramal Imaging; Servier; Takeda Pharmaceutical Company; and Transition Therapeutics.

The Canadian Institutes of Health Research is providing funds to support ADNI clinical sites in Canada. Private sector contributions are facilitated by the Foundation for the National Institutes of Health (www.fnih.org).

The grantee organization is the Northern California Institute for Research and Education, and the study is coordinated by the Alzheimer\textquotesingle s Disease Cooperative Study at the University of California, San Diego. ADNI data are disseminated by the Laboratory for Neuro Imaging at the University of Southern California. We thank Drs. D. Stephen Snyder and Marilyn Miller from NIA who are ex-officio ADGC members.

Support was also from the Alzheimer's Association (LAF, IIRG-08-89720; MP-V, IIRG-05-14147) and the US Department of Veterans Affairs Administration, Office of Research and Development, Biomedical Laboratory Research Program. P.S.G.-H. is supported by Wellcome Trust, Howard Hughes Medical Institute, and the Canadian Institute of Health Research.

\section*{References}
\begingroup\small\setlength{\parindent}{0pt}
\setlength{\parskip}{3pt}\raggedright
\hangindent=1.5em\hangafter=1 Aksman, L.M., Wijeratne, P.A., Oxtoby, N.P., Eshaghi, A., Shand, C., Altmann, A., Alexander, D.C., Young, A.L., 2021. pySuStaIn: A Python implementation of the Subtype and Stage Inference algorithm. SoftwareX 16, 100811. \url{https://doi.org/10.1016/j.softx.2021.100811}

\hangindent=1.5em\hangafter=1 Bellenguez, C., Küçükali, F., Jansen, I.E., et al., 2022. New insights into the genetic etiology of Alzheimer\textquotesingle s disease and related dementias. Nat Genet 54, 412--436. \url{https://doi.org/10.1038/s41588-022-01024-z}

\hangindent=1.5em\hangafter=1 Benjamini, Y., Hochberg, Y., 1995. Controlling the False Discovery Rate: A Practical and Powerful Approach to Multiple Testing. Journal of the Royal Statistical Society: Series B (Methodological) 57, 289--300. \url{https://doi.org/10.1111/j.2517-6161.1995.tb02031.x}

\hangindent=1.5em\hangafter=1 Braak, H., Alafuzoff, I., Arzberger, T., et al., 2006. Staging of Alzheimer disease-associated neurofibrillary pathology using paraffin sections and immunocytochemistry. Acta Neuropathol 112, 389--404. \url{https://doi.org/10.1007/s00401-006-0127-z}

\hangindent=1.5em\hangafter=1 Braak, H., Braak, E., 1991. Neuropathological stageing of Alzheimer-related changes. Acta Neuropathol 82, 239--259. \url{https://doi.org/10.1007/BF00308809}

\hangindent=1.5em\hangafter=1 Brady, O.A., Zheng, Y., Murphy, K., Huang, M., Hu, F., 2013. The frontotemporal lobar degeneration risk factor, TMEM106B, regulates lysosomal morphology and function. Human Molecular Genetics 22, 685--695. \url{https://doi.org/10.1093/hmg/dds475}

\hangindent=1.5em\hangafter=1 Chen, Y., Yang, Y., 2021. The One Standard Error Rule for Model Selection: Does It Work? Stats 4, 868--892. \url{https://doi.org/10.3390/stats4040051}

\hangindent=1.5em\hangafter=1 Claros-Olivares, C.C., Clements, R.G., McIlvain, G., Johnson, C.L., Brockmeier, A.J., 2025. MRI-based whole-brain elastography and volumetric measurements to predict brain age. Biology Methods and Protocols 10, bpae086. \url{https://doi.org/10.1093/biomethods/bpae086}

\hangindent=1.5em\hangafter=1 Corder, E.H., Saunders, A.M., Strittmatter, W.J., Schmechel, D.E., Gaskell, P.C., Small, G.W., Roses, A.D., Haines, J.L., Pericak-Vance, M.A., 1993. Gene Dose of Apolipoprotein E Type 4 Allele and the Risk of Alzheimer\textquotesingle s Disease in Late Onset Families. Science 261, 921--923. \url{https://doi.org/10.1126/science.8346443}

\hangindent=1.5em\hangafter=1 Das, S., Forer, L., Schönherr, S., et al., 2016. Next-generation genotype imputation service and methods. Nat Genet 48, 1284--1287. \url{https://doi.org/10.1038/ng.3656}

\hangindent=1.5em\hangafter=1 Farrer, L.A., Cupples, L.A., Haines, J.L., Hyman, B., Kukull, W.A., Mayeux, R., Myers, R.H., Pericak-Vance, M.A., Risch, N., van Duijn, C.M., 1997. Effects of Age, Sex, and Ethnicity on the Association Between Apolipoprotein E Genotype and Alzheimer Disease: A Meta-analysis. JAMA 278, 1349--1356. \url{https://doi.org/10.1001/jama.1997.03550160069041}

\hangindent=1.5em\hangafter=1 Ferreira, D., Nordberg, A., Westman, E., 2020. Biological subtypes of Alzheimer disease: A systematic review and meta-analysis. Neurology 94, 436--448. \url{https://doi.org/10.1212/WNL.0000000000009058}

\hangindent=1.5em\hangafter=1 Firth, D., 1993. Bias reduction of maximum likelihood estimates. Biometrika 80, 27--38. \url{https://doi.org/10.1093/biomet/80.1.27}

\hangindent=1.5em\hangafter=1 Fonteijn, H.M., Modat, M., Clarkson, M.J., Barnes, J., Lehmann, M., Hobbs, N.Z., Scahill, R.I., Tabrizi, S.J., Ourselin, S., Fox, N.C., Alexander, D.C., 2012. An event-based model for disease progression and its application in familial Alzheimer\textquotesingle s disease and Huntington\textquotesingle s disease. NeuroImage 60, 1880--1889. \url{https://doi.org/10.1016/j.neuroimage.2012.01.062}

\hangindent=1.5em\hangafter=1 Heinze, G., Schemper, M., 2002. A solution to the problem of separation in logistic regression. Statistics in Medicine 21, 2409--2419. \url{https://doi.org/10.1002/sim.1047}

\hangindent=1.5em\hangafter=1 Hyman, B.T., Phelps, C.H., Beach, T.G., Bigio, E.H., Cairns, N.J., Carrillo, M.C., Dickson, D.W., Duyckaerts, C., Frosch, M.P., Masliah, E., Mirra, S.S., Nelson, P.T., Schneider, J.A., Thal, D.R., Thies, B., Trojanowski, J.Q., Vinters, H.V., Montine, T.J., 2012. National Institute on Aging--Alzheimer\textquotesingle s Association guidelines for the neuropathologic assessment of Alzheimer\textquotesingle s disease. Alzheimer\textquotesingle s \& Dementia 8, 1--13. \url{https://doi.org/10.1016/j.jalz.2011.10.007}

\hangindent=1.5em\hangafter=1 Katsumata, Y., Shade, L.M.P., Hohman, T.J., Schneider, J.A., Bennett, D.A., Farfel, J.M., Kukull, W.A., Fardo, D.W., Nelson, P.T., 2022. Multiple gene variants linked to Alzheimer\textquotesingle s-type clinical dementia via GWAS are also associated with non-Alzheimer\textquotesingle s neuropathologic entities. Neurobiology of Disease 174, 105880. \url{https://doi.org/10.1016/j.nbd.2022.105880}

\hangindent=1.5em\hangafter=1 Kingma, D.P., Welling, M., 2013. Auto-encoding variational bayes. arXiv preprint arXiv:1312.6114.

\hangindent=1.5em\hangafter=1 Kuhn, H.W., 1955. The Hungarian method for the assignment problem. Naval Research Logistics Quarterly 2, 83--97. \url{https://doi.org/10.1002/nav.3800020109}

\hangindent=1.5em\hangafter=1 Kunkle, B.W., Grenier-Boley, B., Sims, R., et al., 2019. Genetic meta-analysis of diagnosed Alzheimer\textquotesingle s disease identifies new risk loci and implicates Aβ, tau, immunity and lipid processing. Nat Genet 51, 414--430. \url{https://doi.org/10.1038/s41588-019-0358-2}

\hangindent=1.5em\hangafter=1 Lam, B., Masellis, M., Freedman, M., et al., 2013. Clinical, imaging, and pathological heterogeneity of the Alzheimer\textquotesingle s disease syndrome. Alz Res Therapy 5, 1. \url{https://doi.org/10.1186/alzrt155}

\hangindent=1.5em\hangafter=1 Latimer, C.S., Walker, R.L., Bogdani, M., et al., 2026. Neuropathologic features of cognitively defined Alzheimer\textquotesingle s disease subgroups in the Adult Changes in Thought study. Alzheimer\textquotesingle s Dement. 22, e71938. \url{https://doi.org/10.1002/alz.71938}

\hangindent=1.5em\hangafter=1 McInnes, L., Healy, J., Melville, J., 2018. Umap: Uniform manifold approximation and projection for dimension reduction. arXiv preprint arXiv:1802.03426.

\hangindent=1.5em\hangafter=1 Mirra, S.S., Heyman, A., McKeel, D., Sumi, S.M., Crain, B.J., Brownlee, L.M., Vogel, F.S., Hughes, J.P., van Belle, G., Berg, L., participating CERAD neuropathologists, 1991. The Consortium to Establish a Registry for Alzheimer\textquotesingle s Disease (CERAD). Part II. Standardization of the neuropathologic assessment of Alzheimer\textquotesingle s disease. Neurology 41, 479--486. \url{https://doi.org/10.1212/WNL.41.4.479}

\hangindent=1.5em\hangafter=1 Montine, T.J., Phelps, C.H., Beach, T.G., et al., 2012. National Institute on Aging--Alzheimer\textquotesingle s Association guidelines for the neuropathologic assessment of Alzheimer\textquotesingle s disease: a practical approach. Acta Neuropathol 123, 1--11. \url{https://doi.org/10.1007/s00401-011-0910-3}

\hangindent=1.5em\hangafter=1 Murray, M.E., Graff-Radford, N.R., Ross, O.A., Petersen, R.C., Duara, R., Dickson, D.W., 2011. Neuropathologically defined subtypes of Alzheimer\textquotesingle s disease with distinct clinical characteristics: A retrospective study. The Lancet Neurology 10, 785--796. \url{https://doi.org/10.1016/S1474-4422(11)70156-9}

\hangindent=1.5em\hangafter=1 Nelson, P.T., Alafuzoff, I., Bigio, E.H., Bouras, C., Braak, H., Cairns, N.J., Castellani, R.J., Crain, B.J., Davies, P., Del Tredici, K., et al., 2012. Correlation of Alzheimer Disease Neuropathologic Changes With Cognitive Status: A Review of the Literature. Journal of Neuropathology \& Experimental Neurology 71, 362--381. \url{https://doi.org/10.1097/NEN.0b013e31825018f7}

\hangindent=1.5em\hangafter=1 Nelson, P.T., Brayne, C., Flanagan, M.E., et al., 2022. Frequency of LATE neuropathologic change across the spectrum of Alzheimer\textquotesingle s disease neuropathology: combined data from 13 community-based or population-based autopsy cohorts. Acta Neuropathol 144, 27--44. \url{https://doi.org/10.1007/s00401-022-02444-1}

\hangindent=1.5em\hangafter=1 Nelson, P.T., Dickson, D.W., Trojanowski, J.Q., Jack, C.R., Boyle, P.A., Arfanakis, K., Rademakers, R., Alafuzoff, I., Attems, J., Brayne, C., et al., 2019. Limbic-predominant age-related TDP-43 encephalopathy (LATE): consensus working group report. Brain 142, 1503--1527. \url{https://doi.org/10.1093/brain/awz099}

\hangindent=1.5em\hangafter=1 Nelson, P.T., Jicha, G.A., Schmitt, F.A., Liu, H., Davis, D.G., Mendiondo, M.S., Abner, E.L., Markesbery, W.R., 2007. Clinicopathologic Correlations in a Large Alzheimer Disease Center Autopsy Cohort: Neuritic Plaques and Neurofibrillary Tangles "Do Count" When Staging Disease Severity. Journal of Neuropathology \& Experimental Neurology 66, 1136--1146. \url{https://doi.org/10.1097/nen.0b013e31815c5efb}

\hangindent=1.5em\hangafter=1 Neltner, J.H., Abner, E.L., Schmitt, F.A., Denison, S.K., Anderson, S., Patel, E., Nelson, P.T., 2012. Digital Pathology and Image Analysis for Robust High-Throughput Quantitative Assessment of Alzheimer Disease Neuropathologic Changes. Journal of Neuropathology \& Experimental Neurology 71, 1075--1085. \url{https://doi.org/10.1097/NEN.0b013e3182768de4}

\hangindent=1.5em\hangafter=1 Ossenkoppele, R., Pijnenburg, Y.A.L., Perry, D.C., Cohn-Sheehy, B.I., Scheltens, N.M.E., Vogel, J.W., Kramer, J.H., van der Vlies, A.E., La Joie, R., Rosen, H.J., et al., 2015. The behavioural/dysexecutive variant of Alzheimer\textquotesingle s disease: clinical, neuroimaging and pathological features. Brain 138, 2732--2749. \url{https://doi.org/10.1093/brain/awv191}

\hangindent=1.5em\hangafter=1 Rademakers, R., Eriksen, J.L., Baker, M., Robinson, T., Ahmed, Z., Lincoln, S.J., Finch, N., Rutherford, N.J., Crook, R.J., Josephs, K.A., et al., 2008. Common variation in the miR-659 binding-site of GRN is a major risk factor for TDP43-positive frontotemporal dementia. Human Molecular Genetics 17, 3631--3642. \url{https://doi.org/10.1093/hmg/ddn257}

\hangindent=1.5em\hangafter=1 Rhodus, E.K., Barber, J., Kryscio, R.J., et al., 2022. Frontotemporal neurofibrillary tangles and cerebrovascular lesions are associated with autism spectrum behaviors in late-life dementia. J Neurol 269, 5105--5113. \url{https://doi.org/10.1007/s00415-022-11167-y}

\hangindent=1.5em\hangafter=1 Runje, D., Shankaranarayana, S.M., 2023. Constrained monotonic neural networks, in: International Conference on Machine Learning. PMLR, pp. 29338--29353.

\hangindent=1.5em\hangafter=1 Scheltens, N.M.E., Tijms, B.M., Koene, T., Barkhof, F., Teunissen, C.E., Wolfsgruber, S., Wagner, M., Kornhuber, J., Peters, O., Cohn-Sheehy, B.I., et al., 2017. Cognitive subtypes of probable Alzheimer\textquotesingle s disease robustly identified in four cohorts. Alzheimer\textquotesingle s \& Dementia 13, 1226--1236. \url{https://doi.org/10.1016/j.jalz.2017.03.002}

\hangindent=1.5em\hangafter=1 Schmitt, F.A., Nelson, P.T., Abner, E., Scheff, S., Jicha, G.A., Smith, C., Cooper, G., Mendiondo, M., Danner, D.D., Van Eldik, L.J., Caban-Holt, A., Lovell, M.A., Kryscio, R.J., 2012. University of Kentucky Sanders-Brown Healthy Brain Aging Volunteers: Donor Characteristics, Procedures and Neuropathology. Current Alzheimer Research 9, 724--733. \url{https://doi.org/10.2174/156720512801322591}

\hangindent=1.5em\hangafter=1 Schmitt, F.A., Abner, E.L., Fardo, D.W., Gold, B.T., Jicha, G.A., Kryscio, R.J., Lee, D.C., Nelson, P.T., Van Eldik, L.J., 2025. Celebrating 40 years of the University of Kentucky Alzheimer\textquotesingle s Disease Research Center. Alzheimer\textquotesingle s \& Dementia 21, e70181. \url{https://doi.org/10.1002/alz.70181}

\hangindent=1.5em\hangafter=1 Shade, L.M.P., Katsumata, Y., Abner, E.L., et al., 2024. GWAS of multiple neuropathology endophenotypes identifies new risk loci and provides insights into the genetic risk of dementia. Nat Genet 56, 2407--2421. \url{https://doi.org/10.1038/s41588-024-01939-9}

\hangindent=1.5em\hangafter=1 Shahidehpour, R.K., Neltner, A.M., Klusty, M.A., Corbett, C., Gonzalez, A.D., Gutman, D.A., et al., 2026. Data-driven thresholds for standardized classification of severe Alzheimer\textquotesingle s disease neuropathology using digital neuropathology. Brain Pathology 36, e70102. \url{https://doi.org/10.1111/bpa.70102}

\hangindent=1.5em\hangafter=1 Székely, G.J., Rizzo, M.L., 2013. Energy statistics: A class of statistics based on distances. Journal of Statistical Planning and Inference 143, 1249--1272. \url{https://doi.org/10.1016/j.jspi.2013.03.018}

\hangindent=1.5em\hangafter=1 Tang-Wai, D.F., Graff-Radford, N.R., Boeve, B.F., Dickson, D.W., Parisi, J.E., Crook, R., Caselli, R.J., Knopman, D.S., Petersen, R.C., 2004. Clinical, genetic, and neuropathologic characteristics of posterior cortical atrophy. Neurology 63, 1168--1174. \url{https://doi.org/10.1212/01.WNL.0000140289.18472.15}

\hangindent=1.5em\hangafter=1 Thal, D.R., Rüb, U., Orantes, M., Braak, H., 2002. Phases of Aβ-deposition in the human brain and its relevance for the development of AD. Neurology 58, 1791--1800. \url{https://doi.org/10.1212/WNL.58.12.1791}

\hangindent=1.5em\hangafter=1 Van Deerlin, V.M., Sleiman, P.M.A., Martinez-Lage, M., et al., 2010. Common variants at 7p21 are associated with frontotemporal lobar degeneration with TDP-43 inclusions. Nat Genet 42, 234--239. \url{https://doi.org/10.1038/ng.536}

\hangindent=1.5em\hangafter=1 Vogel, J.W., Young, A.L., Oxtoby, N.P., et al., 2021. Four distinct trajectories of tau deposition identified in Alzheimer\textquotesingle s disease. Nat Med 27, 871--881. \url{https://doi.org/10.1038/s41591-021-01309-6}

\hangindent=1.5em\hangafter=1 Whitwell, J.L., Dickson, D.W., Murray, M.E., et al., 2012. Neuroimaging correlates of pathologically defined subtypes of Alzheimer\textquotesingle s disease: a case-control study. The Lancet Neurology 11, 868--877. \url{https://doi.org/10.1016/S1474-4422(12)70200-4}

\hangindent=1.5em\hangafter=1 Young, A.L., Marinescu, R.V., Oxtoby, N.P., et al., 2018. Uncovering the heterogeneity and temporal complexity of neurodegenerative diseases with Subtype and Stage Inference. Nat Commun 9, 4273. \url{https://doi.org/10.1038/s41467-018-05892-0}

\hangindent=1.5em\hangafter=1 Young, A.L., Oxtoby, N.P., Garbarino, S., et al., 2024. Data-driven modelling of neurodegenerative disease progression: thinking outside the black box. Nat. Rev. Neurosci. 25, 111--130. \url{https://doi.org/10.1038/s41583-023-00779-6}
\endgroup

\clearpage
\appendix
\section*{Supplementary Material}
\addcontentsline{toc}{section}{Supplementary Material}
\setcounter{figure}{0}
\renewcommand{\thefigure}{S\arabic{figure}}
\captionsetup[figure]{name=Figure}
\subsection*{Supplementary Methods}

\subsubsection*{S1. Normalization}

Subjects are indexed by \(i\) and the \(D = 14\) regional measures by \(j\). For each measure, the ordinary least-squares slope \(\widehat{\beta}_{j}\) of the raw measurement on age at death \(a_{i}\) was estimated in control subjects only, and every subject's value was age-corrected relative to the mean control age \(\bar{a}_{\mathrm{ctrl}}\):

\begin{equation}\tag{S1}x'_{i,j} = x_{i,j} - \widehat{\beta}_{j}\,\bigl( a_{i} - \bar{a}_{\mathrm{ctrl}} \bigr).\end{equation}

Age-corrected values were converted to control-anchored \(z\)-scores,

\begin{equation}\tag{S2}z_{i,j} = \max\Bigl( \frac{x'_{i,j} - m_{j}}{s_{j}},\, 0 \Bigr),\qquad s_{j} = \max\bigl( \mathrm{SD}_{j},\ 0.25 \cdot \operatorname{median}_{j}(\mathrm{SD}) \bigr),\end{equation}

where \(m_{j}\) is the control median of the age-corrected measure and \(\mathrm{SD}_{j}\) its standard deviation across the full cohort. Each \(z\)-score was winsorized at the 99th percentile of its cohort distribution. The floor is intended as a soft minimum but, in the configuration used, acts as a hard floor at \(z = 0\). After exclusion of subjects at the floor on all 14 measures (five in each cohort: 264 to 259 discovery and 231 to 226 validation subjects), 29.0\% of all discovery entries and 16.0\% of all validation entries lay exactly at the floor; by measure, the fraction ranged from 24.7\% to 34.0\% in the discovery cohort and from 8.4\% to 23.0\% in the validation cohort, with the highest values for parietal and frontal NFT density in the discovery cohort and for occipital NFT, subicular and hippocampal neuritic plaque counts in the validation cohort. Sensitivity analyses with the floor at \emph{z} = −0.5 and with no floor are reported in Table S3D. Each remaining measure was rescaled to \(\lbrack 0,1\rbrack\) for model input.

\subsubsection*{S2. Generative model}

For subject \(i\), CONTINUUM assumes a latent subtype \(z_{i} \in \{ 1,\ldots,K\}\) and stage \(\phi_{i} \in \lbrack 0,1\rbrack\), with observed vector \(x_{i} \in \mathbb{R}^{D}\):

\begin{align*}
z_{i} &\sim \mathrm{Categorical}(1/K,\ldots,1/K),\\
\phi_{i} &\sim \mathrm{Beta}(2,2),\\
x_{i} \mid z_{i} = k,\phi_{i} &\sim \mathcal{N}\bigl( \boldsymbol{\mu}_{k}( \phi_{i} ),\ \operatorname{diag}\boldsymbol{\sigma}^{2}( \phi_{i} ) \bigr),
\end{align*}

where \(\boldsymbol{\mu}_{k}( \cdot )\) is monotone non-decreasing in \(\phi\). The symmetric \(\mathrm{Beta}(2,2)\) prior mildly discourages stage mass collapsing onto the endpoints. Subjects sharing a subtype need not share a stage. No demographic, clinical or genetic covariate enters the model.

\subsubsection*{S3. Trajectory network}

For subtype \(k\) and measure \(j\), the trajectory is monotone and piecewise-linear on \(N\) equally spaced knots. Unconstrained parameters \(r_{k,j,1:N}\) are mapped to non-negative increments, accumulated and passed through a shifted sigmoid:

\[\delta_{k,j,n} = s\,\operatorname{softplus}( r_{k,j,n} ),\qquad g_{k,j,n} = \sum_{m = 1}^{n}\delta_{k,j,m},\qquad \widetilde{\mu}_{k,j,n} = \sigma( g_{k,j,n} - c ),\]

with a zero-valued knot prepended, so every curve begins near its lower bound (\(\sigma( - c) \approx 0\)). The value at stage \(\phi\) is linear interpolation between bracketing knots,

\[\mu_{k,j}(\phi) = (1 - \lambda)\,\widetilde{\mu}_{k,j,n_{\ell}} + \lambda\,\widetilde{\mu}_{k,j,n_{\ell} + 1},\qquad n_{\ell} = \lfloor N\phi\rfloor,\ \lambda = N\phi - n_{\ell}.\]

Because increments are non-negative, curves can only rise or plateau; monotonicity is imposed by construction rather than by penalty (Runje and Shankaranarayana, 2023). The curve is continuous but piecewise-linear. The observation log-variance is an affine function of \(\phi\), clipped to a stable range, so dispersion can change along the progression axis. For each measure \emph{j}, log σ\textsubscript{j}\textsuperscript{2}(ϕ) = a\textsubscript{j} + b\textsubscript{j}ϕ, with a\textsubscript{j} and b\textsubscript{j} learned and shared across subtypes.

\subsubsection*{S4. Inference network}

A shared multilayer perceptron with two hidden layers of width 48 (ELU activation and layer normalization after each) feeds three linear heads: \(K\) subtype logits \(f_{z}(x)\), and \(K\) pairs of positive Beta shape parameters \(\alpha_{k}(x),\beta_{k}(x)\) obtained by a shifted softplus:

\[q(z = k \mid x) = \operatorname{softmax}_{k} f_{z}(x),\qquad q(\phi \mid z = k,x) = \mathrm{Beta}\bigl( \alpha_{k}(x),\beta_{k}(x) \bigr).\]

Inference is amortized: all posterior parameters come from one forward pass.

\subsubsection*{S5. Objective}

The per-subject evidence lower bound, marginalizing over the discrete subtype, is

\begin{multline*}
\mathrm{ELBO}_{i} = \sum_{k = 1}^{K} q( z_{i} = k \mid x_{i} )\Bigl[\mathbb{E}_{\phi \sim q( \phi \mid z_{i} = k,x_{i} )}\log\mathcal{N}\bigl( x_{i} \mid \boldsymbol{\mu}_{k}(\phi),\boldsymbol{\sigma}^{2}(\phi) \bigr)\\
 - \mathrm{KL}\bigl( q( \phi \mid z_{i} = k,x_{i} ) \,\|\, \mathrm{Beta}(2,2) \bigr)\Bigr] - \mathrm{KL}\bigl( q( z_{i} \mid x_{i} ) \,\|\, \mathrm{Uniform}(K) \bigr).
\end{multline*}

The expectation is approximated by a short Monte Carlo average using the pathwise Beta sampler. The training loss is

\[\mathcal{L} = -\operatorname{mean}_{i}( \mathrm{ELBO}_{i} ) - \lambda_{\mathrm{div}}\mathcal{R}_{\mathrm{div}} - \lambda_{\mathrm{ent}}\mathcal{R}_{\mathrm{ent}} + \lambda_{\mathrm{cov}}\mathcal{R}_{\mathrm{cov}},\]

with \(\left( \lambda_{\mathrm{div}},\lambda_{\mathrm{ent}} \right) = (1,2)\). \(\mathcal{R}_{\mathrm{div}}\) is the mean pairwise distance between subtype trajectories at \(\phi = 1\) (discouraging trajectory collapse); \(\mathcal{R}_{\mathrm{ent}} = - \sum_{k}\bar{w}_{k}\log\bar{w}_{k}\), where \(\bar{w}_{k}\) is the batch-averaged responsibility of subtype \(k\) (discouraging a single dominant subtype).

\subsubsection*{S6. Constraining unsupported trajectory tails}

At \(r_{k,j,n} \approx 0\) the increment is \(s \cdot \operatorname{softplus}(0) = 0.3\log 2 \approx 0.208\), so knots in late-stage regions that a subtype's subjects do not reach receive little reconstruction gradient and, under weight decay, are pulled toward this non-zero default, producing a spurious late rise in small subtypes. Two measures address this. Weight decay is applied to the inference network only. A coverage-weighted shrinkage penalty

\[\mathcal{R}_{\mathrm{cov}} = \sum_{k = 1}^{K}\sum_{j = 1}^{D}\sum_{n = 1}^{N}\bigl( 1 - c_{k,n} \bigr)\,\delta_{k,j,n}\]

shrinks increments where coverage \(c_{k,n} \in \lbrack 0,1\rbrack\), a Gaussian-smoothed histogram of the subtype's posterior stage mass (detached from the gradient), is low. A global negative bias on the pre-softplus argument was explored and not adopted, because it did not fully resolve the artifact and suppressed genuine rise in well-supported regions.

\subsubsection*{S7. Selection of the number of subtypes}

For \(K = 1,\ldots,12\), ten-fold cross-validation trained a fresh model per partition and recorded held-out fit. With \(K^{\star}\) the best value and \(\mathrm{SE}( K^{\star} )\) its standard error across folds, the selected value was the smallest \(K\) within one standard error of the best (Chen and Yang, 2021). The rule was applied separately in each cohort. All normalization parameters (S1) were estimated within each training partition and applied to the held-out partition, and the cross-validation was repeated with five random seeds (42, 1, 2, 3 and 4).

\subsubsection*{S8. Configuration and training}

Trajectory network: \(N = 20\) knots, softplus scale \(s = 0.3\), sigmoid shift \(c = 3\) (\(\sigma( - 3) \approx 0.047\)); \(N\) was not swept formally. Coverage penalty \(\lambda_{\mathrm{cov}} = 0.05\), chosen in a small manual sweep as the largest value that substantially reduced spurious late-stage rise without visibly flattening genuine slope. Final models: 5,000 epochs of full-batch AdamW, learning rate \(2 \times 10^{- 3}\), cosine annealing, gradient-norm clipping, weight decay \(10^{- 5}\) on the inference network only; the KL terms were annealed from zero over the first 1,500 epochs. Seed 42 in each cohort; the two fits share the seed but are trained on disjoint subjects from independent initializations. Subtype assignment is the posterior mode; stage is the posterior mean \(\alpha_{k}/\left( \alpha_{k} + \beta_{k} \right)\) of the assigned subtype with a 90\% credible interval from Beta quantiles.

\subsubsection*{S9. Comparison with pySuStaIn}

pySuStaIn (Aksman et al., 2021) was run on the same discovery cohort (\(n = 259\)) and the same 14 preprocessed measures at \(K = 5\) (primary) and \(K = 10\) (sensitivity), with 25 start points and 100,000 MCMC iterations. It was also run on the validation cohort (\emph{n} = 226) with the same preprocessing; there the K = 5 assignments were strongly imbalanced rather than collapsed (218, 3, 1, 0 and 4 subjects). Both methods were run on the same NVIDIA DGX system. Positional variance diagrams (PVDs) summarize uncertainty in pySuStaIn event ordering; CONTINUUM trajectories are shown in PVD style for qualitative comparison only, as the two plots summarize different model outputs.

\clearpage
\subsection*{Supplementary Tables}
\begingroup\footnotesize

\bigskip\noindent\textbf{Table S1.} The three SNPs with the highest and the three with the lowest relative dosage read from each cohort's own subtype--SNP association heatmap (main text Fig.~5), independently and prior to any cross-cohort comparison.

\textbf{(A) Discovery cohort (NEW).}

\begin{longtable}[]{@{}
  >{\raggedright\arraybackslash}p{(\columnwidth - 4\tabcolsep) * \real{0.1052}}
  >{\raggedright\arraybackslash}p{(\columnwidth - 4\tabcolsep) * \real{0.4409}}
  >{\raggedright\arraybackslash}p{(\columnwidth - 4\tabcolsep) * \real{0.4539}}@{}}
\toprule\noalign{}
\begin{minipage}[b]{\linewidth}\raggedright
Subtype
\end{minipage} & \begin{minipage}[b]{\linewidth}\raggedright
Highest relative dosage (top 3)
\end{minipage} & \begin{minipage}[b]{\linewidth}\raggedright
Lowest relative dosage (top 3)
\end{minipage} \\
\midrule\noalign{}
\endhead
\bottomrule\noalign{}
\endlastfoot
S1 & rs7767350\_T, rs429358\_C, rs4277405\_C & rs5848\_T, rs73223431\_T, rs12590654\_A \\
S2 & rs5848\_T, rs429358\_C, rs73223431\_T & rs7412\_T, rs7384878\_C, rs12151021\_A \\
S3 & rs12151021\_A, rs1582763\_A, rs7412\_T & rs429358\_C, rs3851179\_T, rs1990622\_G \\
S4 & rs429358\_C, rs1990622\_G, rs4277405\_C & rs12590654\_A, rs11787077\_C, rs7767350\_T \\
S5 & rs7767350\_T, rs12590654\_A, rs3851179\_T & rs7384878\_C, rs1990622\_G, rs6014724\_G \\
\end{longtable}

\textbf{(B) Validation cohort (OLD).}

\begin{longtable}[]{@{}
  >{\raggedright\arraybackslash}p{(\columnwidth - 4\tabcolsep) * \real{0.1034}}
  >{\raggedright\arraybackslash}p{(\columnwidth - 4\tabcolsep) * \real{0.4477}}
  >{\raggedright\arraybackslash}p{(\columnwidth - 4\tabcolsep) * \real{0.4489}}@{}}
\toprule\noalign{}
\begin{minipage}[b]{\linewidth}\raggedright
Subtype
\end{minipage} & \begin{minipage}[b]{\linewidth}\raggedright
Highest relative dosage (top 3)
\end{minipage} & \begin{minipage}[b]{\linewidth}\raggedright
Lowest relative dosage (top 3)
\end{minipage} \\
\midrule\noalign{}
\endhead
\bottomrule\noalign{}
\endlastfoot
S1 & rs1990622\_G, rs429358\_C, rs679515\_T & rs12151021\_A, rs4277405\_C, rs7767350\_T \\
S2 & rs4277405\_C, rs11787077\_C, rs12151021\_A & rs5848\_T, rs679515\_T, rs6733839\_T \\
S3 & rs12590654\_A, rs7412\_T, rs11787077\_C & rs429358\_C, rs1990622\_G, rs6733839\_T \\
S4 & rs429358\_C, rs12151021\_A, rs6605556\_G & rs11787077\_C, rs1582763\_A, rs12590654\_A \\
S5 & rs5848\_T, rs1582763\_A, rs6733839\_T & rs4277405\_C, rs6605556\_G, rs11218343\_C \\
\end{longtable}

\bigskip\noindent\textbf{Table S2.} Candidate SNP panel. Each variable is written as rsID\_allele, where the allele is the one whose copies (0, 1 or 2) were counted as dosage.

\begin{longtable}[]{@{}
  >{\raggedright\arraybackslash}p{(\columnwidth - 4\tabcolsep) * \real{0.2848}}
  >{\raggedright\arraybackslash}p{(\columnwidth - 4\tabcolsep) * \real{0.3663}}
  >{\raggedright\arraybackslash}p{(\columnwidth - 4\tabcolsep) * \real{0.3489}}@{}}
\toprule\noalign{}
\begin{minipage}[b]{\linewidth}\raggedright
Variable
\end{minipage} & \begin{minipage}[b]{\linewidth}\raggedright
Locus
\end{minipage} & \begin{minipage}[b]{\linewidth}\raggedright
Note
\end{minipage} \\
\midrule\noalign{}
\endhead
\bottomrule\noalign{}
\endlastfoot
rs679515\_T & \emph{CR1} & \\
rs6733839\_T & \emph{BIN1} & \\
rs6605556\_G & \emph{HLA-DQA1} & \\
rs75932628\_A & \emph{TREM2} & excluded (singleton) \\
rs75932628\_T & \emph{TREM2} & \\
rs1185453131\_A & -- & excluded (singleton) \\
rs7767350\_T & \emph{CD2AP} & \\
rs1990622\_G & \emph{TMEM106B} & \\
rs7384878\_C & \emph{SPDYE3} & \\
rs73223431\_T & \emph{PTK2B} & \\
rs11787077\_C & \emph{CLU} & \\
rs1582763\_A & \emph{MS4A4A} & \\
rs3851179\_T & \emph{EED} (\emph{PICALM} region) & \\
rs11218343\_A & \emph{SORL1} & excluded (singleton) \\
rs11218343\_C & \emph{SORL1} & \\
rs12590654\_A & \emph{SLC24A4} & \\
rs77834210\_G & -- & excluded (singleton) \\
rs5848\_T & \emph{GRN} & \\
rs114894665\_A & -- & excluded (singleton) \\
rs4277405\_C & \emph{ACE} & \\
rs12151021\_A & \emph{ABCA7} & \\
rs1056815951\_A & -- & excluded (singleton) \\
rs429358\_C & \emph{APOE} & \\
rs7412\_T & \emph{APOE} & \\
rs6014724\_G & \emph{CASS4} & \\
\end{longtable}

Locus names follow Katsumata et al. (2022) and Bellenguez et al. (2022); rs1990622 (\emph{TMEM106B}) and rs429358/rs7412 (\emph{APOE}) are established risk variants. ``--'', locus not annotated in these sources. Variables marked ``excluded'' were observed as singletons in either cohort and were excluded from all analyses, leaving 19 SNPs.

\bigskip\noindent\textbf{Table S3.} Robustness of the CONTINUUM subgroup solution (main text Section 3.2). (A) Posterior probability of the assigned subtype, and the discovery S4-versus-S5 candidate associations restricted to confidently assigned subjects. (B) Refits of the final K = 5 model with five random seeds. (C) Penalty ablation. (D) Floor sensitivity. (E) Cross-cohort pairs across matching weights. (F) Inferred stage versus Braak NFT stage and CERAD score in the validation cohort. ARI, adjusted Rand index against the reported solution after Hungarian matching of subtype labels; refits use K = 5 and 5,000 epochs with the reported settings.

\textbf{(A) Posterior probability of the assigned subtype.}

\begin{longtable}[]{@{}
  >{\raggedright\arraybackslash}p{(\columnwidth - 14\tabcolsep) * \real{0.1842}}
  >{\raggedright\arraybackslash}p{(\columnwidth - 14\tabcolsep) * \real{0.1316}}
  >{\raggedright\arraybackslash}p{(\columnwidth - 14\tabcolsep) * \real{0.0921}}
  >{\raggedright\arraybackslash}p{(\columnwidth - 14\tabcolsep) * \real{0.1184}}
  >{\raggedright\arraybackslash}p{(\columnwidth - 14\tabcolsep) * \real{0.1184}}
  >{\raggedright\arraybackslash}p{(\columnwidth - 14\tabcolsep) * \real{0.1184}}
  >{\raggedright\arraybackslash}p{(\columnwidth - 14\tabcolsep) * \real{0.1184}}
  >{\raggedright\arraybackslash}p{(\columnwidth - 14\tabcolsep) * \real{0.1186}}@{}}
\toprule\noalign{}
\begin{minipage}[b]{\linewidth}\raggedright
Cohort
\end{minipage} & \begin{minipage}[b]{\linewidth}\raggedright
Subtype
\end{minipage} & \begin{minipage}[b]{\linewidth}\raggedright
\emph{n}
\end{minipage} & \begin{minipage}[b]{\linewidth}\raggedright
Mean
\end{minipage} & \begin{minipage}[b]{\linewidth}\raggedright
Median
\end{minipage} & \begin{minipage}[b]{\linewidth}\raggedright
\% ≥ 0.7
\end{minipage} & \begin{minipage}[b]{\linewidth}\raggedright
\% ≥ 0.8
\end{minipage} & \begin{minipage}[b]{\linewidth}\raggedright
\% ≥ 0.9
\end{minipage} \\
\midrule\noalign{}
\endhead
\bottomrule\noalign{}
\endlastfoot
Discovery & all & 259 & 0.85 & 0.95 & 80 & 73 & 64 \\
Discovery & S1 & 44 & 0.85 & 0.97 & 77 & 73 & 66 \\
Discovery & S2 & 34 & 0.86 & 1.00 & 85 & 76 & 65 \\
Discovery & S3 & 97 & 0.87 & 0.95 & 88 & 79 & 70 \\
Discovery & S4 & 50 & 0.80 & 0.91 & 64 & 58 & 50 \\
Discovery & S5 & 34 & 0.87 & 0.98 & 79 & 76 & 65 \\
Validation & all & 226 & 0.89 & 0.98 & 88 & 78 & 69 \\
Validation & S1 & 43 & 0.91 & 0.99 & 91 & 84 & 74 \\
Validation & S2 & 41 & 0.96 & 1.00 & 98 & 93 & 93 \\
Validation & S3 & 57 & 0.78 & 0.88 & 77 & 61 & 39 \\
Validation & S4 & 40 & 0.90 & 1.00 & 90 & 75 & 72 \\
Validation & S5 & 45 & 0.92 & 1.00 & 89 & 84 & 80 \\
\end{longtable}

\textbf{(A, continued) Discovery S4 versus S5 restricted to confidently assigned subjects.}

\begin{longtable}[]{@{}
  >{\raggedright\arraybackslash}p{(\columnwidth - 8\tabcolsep) * \real{0.2000}}
  >{\raggedright\arraybackslash}p{(\columnwidth - 8\tabcolsep) * \real{0.2333}}
  >{\raggedright\arraybackslash}p{(\columnwidth - 8\tabcolsep) * \real{0.1500}}
  >{\raggedright\arraybackslash}p{(\columnwidth - 8\tabcolsep) * \real{0.2667}}
  >{\raggedright\arraybackslash}p{(\columnwidth - 8\tabcolsep) * \real{0.1500}}@{}}
\toprule\noalign{}
\begin{minipage}[b]{\linewidth}\raggedright
Minimum probability
\end{minipage} & \begin{minipage}[b]{\linewidth}\raggedright
SNP
\end{minipage} & \begin{minipage}[b]{\linewidth}\raggedright
\emph{n} S4/S5
\end{minipage} & \begin{minipage}[b]{\linewidth}\raggedright
OR (95\% CI)
\end{minipage} & \begin{minipage}[b]{\linewidth}\raggedright
\emph{p}
\end{minipage} \\
\midrule\noalign{}
\endhead
\bottomrule\noalign{}
\endlastfoot
all & rs7767350\_T & 50/34 & 0.48 (0.22--1.01) & 0.053 \\
all & rs12590654\_A & 50/34 & 0.46 (0.22--0.90) & 0.024 \\
all & rs7384878\_C & 50/34 & 1.58 (0.77--3.36) & 0.21 \\
all & rs429358\_C & 50/34 & 3.16 (1.39--8.10) & 0.0049 \\
≥ 0.7 & rs7767350\_T & 32/27 & 0.51 (0.18--1.34) & 0.18 \\
≥ 0.7 & rs12590654\_A & 32/27 & 0.42 (0.18--0.91) & 0.027 \\
≥ 0.7 & rs7384878\_C & 32/27 & 1.57 (0.71--3.69) & 0.26 \\
≥ 0.7 & rs429358\_C & 32/27 & 2.90 (1.17--8.38) & 0.021 \\
≥ 0.8 & rs7767350\_T & 29/26 & 0.48 (0.16--1.30) & 0.15 \\
≥ 0.8 & rs12590654\_A & 29/26 & 0.32 (0.11--0.75) & 0.0081 \\
≥ 0.8 & rs7384878\_C & 29/26 & 1.36 (0.59--3.31) & 0.48 \\
≥ 0.8 & rs429358\_C & 29/26 & 2.78 (1.10--8.11) & 0.030 \\
\end{longtable}

Firth logistic regression, S4 versus S5, adjusted for age at death and sex.

\textbf{(B) Refits of the final K = 5 model with five random seeds.}

\begin{longtable}[]{@{}
  >{\raggedright\arraybackslash}p{(\columnwidth - 12\tabcolsep) * \real{0.1559}}
  >{\raggedright\arraybackslash}p{(\columnwidth - 12\tabcolsep) * \real{0.0909}}
  >{\raggedright\arraybackslash}p{(\columnwidth - 12\tabcolsep) * \real{0.1299}}
  >{\raggedright\arraybackslash}p{(\columnwidth - 12\tabcolsep) * \real{0.2338}}
  >{\raggedright\arraybackslash}p{(\columnwidth - 12\tabcolsep) * \real{0.1299}}
  >{\raggedright\arraybackslash}p{(\columnwidth - 12\tabcolsep) * \real{0.1038}}
  >{\raggedright\arraybackslash}p{(\columnwidth - 12\tabcolsep) * \real{0.1558}}@{}}
\toprule\noalign{}
\begin{minipage}[b]{\linewidth}\raggedright
Cohort
\end{minipage} & \begin{minipage}[b]{\linewidth}\raggedright
Seed
\end{minipage} & \begin{minipage}[b]{\linewidth}\raggedright
Populated
\end{minipage} & \begin{minipage}[b]{\linewidth}\raggedright
\emph{n} S1/S2/S3/S4/S5
\end{minipage} & \begin{minipage}[b]{\linewidth}\raggedright
Mean prob.
\end{minipage} & \begin{minipage}[b]{\linewidth}\raggedright
ARI
\end{minipage} & \begin{minipage}[b]{\linewidth}\raggedright
\% same subtype
\end{minipage} \\
\midrule\noalign{}
\endhead
\bottomrule\noalign{}
\endlastfoot
Discovery & 42 & 5 & 56/87/46/22/48 & 0.73 & 0.65 & 74 \\
Discovery & 1 & 5 & 93/39/44/42/41 & 0.85 & 0.68 & 79 \\
Discovery & 2 & 5 & 65/42/41/28/83 & 0.79 & 0.49 & 59 \\
Discovery & 3 & 5 & 39/51/35/81/53 & 0.83 & 0.61 & 70 \\
Discovery & 4 & 5 & 99/9/50/41/60 & 0.72 & 0.60 & 69 \\
Validation & 42 & 5 & 55/58/39/34/40 & 0.87 & 0.65 & 81 \\
Validation & 1 & 5 & 40/38/60/45/43 & 0.88 & 0.92 & 96 \\
Validation & 2 & 5 & 50/38/38/49/51 & 0.89 & 0.58 & 77 \\
Validation & 3 & 5 & 44/36/58/52/36 & 0.87 & 0.54 & 64 \\
Validation & 4 & 5 & 36/58/39/55/38 & 0.88 & 0.63 & 76 \\
\end{longtable}

Pairwise ARI between seeds: discovery 0.50--0.72 (mean 0.56); validation 0.44--0.66 (mean 0.55). The seed-42 refit differs from the reported fit because the reported run drew its initial weights after cross-validation and was trained on CPU.

\textbf{(C) Penalty ablation (three seeds).}

\begin{longtable}[]{@{}
  >{\raggedright\arraybackslash}p{(\columnwidth - 12\tabcolsep) * \real{0.1486}}
  >{\raggedright\arraybackslash}p{(\columnwidth - 12\tabcolsep) * \real{0.2433}}
  >{\raggedright\arraybackslash}p{(\columnwidth - 12\tabcolsep) * \real{0.0946}}
  >{\raggedright\arraybackslash}p{(\columnwidth - 12\tabcolsep) * \real{0.1351}}
  >{\raggedright\arraybackslash}p{(\columnwidth - 12\tabcolsep) * \real{0.1351}}
  >{\raggedright\arraybackslash}p{(\columnwidth - 12\tabcolsep) * \real{0.1351}}
  >{\raggedright\arraybackslash}p{(\columnwidth - 12\tabcolsep) * \real{0.1081}}@{}}
\toprule\noalign{}
\begin{minipage}[b]{\linewidth}\raggedright
Cohort
\end{minipage} & \begin{minipage}[b]{\linewidth}\raggedright
Configuration
\end{minipage} & \begin{minipage}[b]{\linewidth}\raggedright
Seed
\end{minipage} & \begin{minipage}[b]{\linewidth}\raggedright
Populated
\end{minipage} & \begin{minipage}[b]{\linewidth}\raggedright
Largest \emph{n}
\end{minipage} & \begin{minipage}[b]{\linewidth}\raggedright
Mean prob.
\end{minipage} & \begin{minipage}[b]{\linewidth}\raggedright
ARI
\end{minipage} \\
\midrule\noalign{}
\endhead
\bottomrule\noalign{}
\endlastfoot
Discovery & Full model & 42 & 5 & 87 & 0.73 & 0.65 \\
Discovery & Full model & 1 & 5 & 93 & 0.85 & 0.68 \\
Discovery & Full model & 2 & 5 & 83 & 0.79 & 0.49 \\
Discovery & No diversity penalty & 42 & 5 & 62 & 0.73 & 0.51 \\
Discovery & No diversity penalty & 1 & 5 & 87 & 0.81 & 0.58 \\
Discovery & No diversity penalty & 2 & 5 & 67 & 0.74 & 0.45 \\
Discovery & No entropy penalty & 42 & 3 & 162 & 0.96 & 0.33 \\
Discovery & No entropy penalty & 1 & 3 & 249 & 0.98 & 0.03 \\
Discovery & No entropy penalty & 2 & 4 & 118 & 0.92 & 0.54 \\
Discovery & Neither penalty & 42 & 5 & 94 & 0.86 & 0.59 \\
Discovery & Neither penalty & 1 & 5 & 92 & 0.90 & 0.56 \\
Discovery & Neither penalty & 2 & 5 & 98 & 0.88 & 0.61 \\
Validation & Full model & 42 & 5 & 58 & 0.87 & 0.65 \\
Validation & Full model & 1 & 5 & 60 & 0.88 & 0.92 \\
Validation & Full model & 2 & 5 & 51 & 0.89 & 0.58 \\
Validation & No diversity penalty & 42 & 5 & 55 & 0.88 & 0.55 \\
Validation & No diversity penalty & 1 & 5 & 58 & 0.87 & 0.77 \\
Validation & No diversity penalty & 2 & 5 & 58 & 0.88 & 0.70 \\
Validation & No entropy penalty & 42 & 3 & 124 & 0.94 & 0.30 \\
Validation & No entropy penalty & 1 & 3 & 149 & 0.95 & 0.24 \\
Validation & No entropy penalty & 2 & 3 & 122 & 0.96 & 0.22 \\
Validation & Neither penalty & 42 & 5 & 69 & 0.87 & 0.54 \\
Validation & Neither penalty & 1 & 5 & 74 & 0.88 & 0.45 \\
Validation & Neither penalty & 2 & 5 & 72 & 0.86 & 0.44 \\
\end{longtable}

\textbf{(D) Floor sensitivity (three seeds; same subjects).}

\begin{longtable}[]{@{}
  >{\raggedright\arraybackslash}p{(\columnwidth - 12\tabcolsep) * \real{0.1467}}
  >{\raggedright\arraybackslash}p{(\columnwidth - 12\tabcolsep) * \real{0.2000}}
  >{\raggedright\arraybackslash}p{(\columnwidth - 12\tabcolsep) * \real{0.0934}}
  >{\raggedright\arraybackslash}p{(\columnwidth - 12\tabcolsep) * \real{0.1866}}
  >{\raggedright\arraybackslash}p{(\columnwidth - 12\tabcolsep) * \real{0.1333}}
  >{\raggedright\arraybackslash}p{(\columnwidth - 12\tabcolsep) * \real{0.1333}}
  >{\raggedright\arraybackslash}p{(\columnwidth - 12\tabcolsep) * \real{0.1066}}@{}}
\toprule\noalign{}
\begin{minipage}[b]{\linewidth}\raggedright
Cohort
\end{minipage} & \begin{minipage}[b]{\linewidth}\raggedright
Floor
\end{minipage} & \begin{minipage}[b]{\linewidth}\raggedright
Seed
\end{minipage} & \begin{minipage}[b]{\linewidth}\raggedright
\% entries at minimum
\end{minipage} & \begin{minipage}[b]{\linewidth}\raggedright
Populated
\end{minipage} & \begin{minipage}[b]{\linewidth}\raggedright
Largest \emph{n}
\end{minipage} & \begin{minipage}[b]{\linewidth}\raggedright
ARI
\end{minipage} \\
\midrule\noalign{}
\endhead
\bottomrule\noalign{}
\endlastfoot
Discovery & z = 0 (reported) & 42 & 29.0 & 5 & 87 & 0.65 \\
Discovery & z = 0 (reported) & 1 & 29.0 & 5 & 93 & 0.68 \\
Discovery & z = 0 (reported) & 2 & 29.0 & 5 & 83 & 0.49 \\
Discovery & z = −0.5 & 42 & 1.9 & 5 & 58 & 0.54 \\
Discovery & z = −0.5 & 1 & 1.9 & 5 & 69 & 0.43 \\
Discovery & z = −0.5 & 2 & 1.9 & 5 & 61 & 0.42 \\
Discovery & No floor & 42 & 0.4 & 5 & 58 & 0.54 \\
Discovery & No floor & 1 & 0.4 & 5 & 66 & 0.41 \\
Discovery & No floor & 2 & 0.4 & 5 & 65 & 0.47 \\
Validation & z = 0 (reported) & 42 & 16.0 & 5 & 58 & 0.65 \\
Validation & z = 0 (reported) & 1 & 16.0 & 5 & 60 & 0.92 \\
Validation & z = 0 (reported) & 2 & 16.0 & 5 & 51 & 0.58 \\
Validation & z = −0.5 & 42 & 0.4 & 5 & 55 & 0.46 \\
Validation & z = −0.5 & 1 & 0.4 & 5 & 52 & 0.81 \\
Validation & z = −0.5 & 2 & 0.4 & 5 & 53 & 0.45 \\
Validation & No floor & 42 & 0.4 & 5 & 56 & 0.46 \\
Validation & No floor & 1 & 0.4 & 5 & 52 & 0.81 \\
Validation & No floor & 2 & 0.4 & 5 & 53 & 0.46 \\
\end{longtable}

\textbf{(E) Cross-cohort pairs across matching weights.}

\begin{longtable}[]{@{}
  >{\raggedright\arraybackslash}p{(\columnwidth - 4\tabcolsep) * \real{0.1389}}
  >{\raggedright\arraybackslash}p{(\columnwidth - 4\tabcolsep) * \real{0.6944}}
  >{\raggedright\arraybackslash}p{(\columnwidth - 4\tabcolsep) * \real{0.1667}}@{}}
\toprule\noalign{}
\begin{minipage}[b]{\linewidth}\raggedright
Weight on ρ
\end{minipage} & \begin{minipage}[b]{\linewidth}\raggedright
Hungarian-optimal pairs (discovery ↔ validation)
\end{minipage} & \begin{minipage}[b]{\linewidth}\raggedright
Total similarity
\end{minipage} \\
\midrule\noalign{}
\endhead
\bottomrule\noalign{}
\endlastfoot
0.0 & N-S1↔O-S2, N-S2↔O-S4, N-S3↔O-S3, N-S4↔O-S1, N-S5↔O-S5 & 3.23 \\
0.1 & N-S1↔O-S2, N-S2↔O-S4, N-S3↔O-S3, N-S4↔O-S1, N-S5↔O-S5 & 3.27 \\
0.2 & N-S1↔O-S2, N-S2↔O-S4, N-S3↔O-S3, N-S4↔O-S1, N-S5↔O-S5 & 3.32 \\
0.3 & N-S1↔O-S2, N-S2↔O-S4, N-S3↔O-S3, N-S4↔O-S1, N-S5↔O-S5 & 3.36 \\
0.4 & N-S1↔O-S2, N-S2↔O-S4, N-S3↔O-S3, N-S4↔O-S1, N-S5↔O-S5 & 3.41 \\
0.5 & N-S1↔O-S2, N-S2↔O-S4, N-S3↔O-S3, N-S4↔O-S1, N-S5↔O-S5 & 3.45 \\
0.6 & N-S1↔O-S2, N-S2↔O-S4, N-S3↔O-S3, N-S4↔O-S1, N-S5↔O-S5 & 3.50 \\
0.7 & N-S1↔O-S2, N-S2↔O-S4, N-S3↔O-S3, N-S4↔O-S1, N-S5↔O-S5 & 3.54 \\
0.8 & N-S1↔O-S2, N-S2↔O-S4, N-S3↔O-S3, N-S4↔O-S1, N-S5↔O-S5 & 3.59 \\
0.9 & N-S1↔O-S2, N-S2↔O-S4, N-S3↔O-S3, N-S4↔O-S1, N-S5↔O-S5 & 3.63 \\
1.0 & N-S1↔O-S2, N-S2↔O-S1, N-S3↔O-S4, N-S4↔O-S3, N-S5↔O-S5 & 3.75 \\
\end{longtable}

Composite similarity S = w·(ρ + 1)/2 + (1 − w)·D; the reported analysis used w = 0.60.

\textbf{(F) Inferred stage versus Braak NFT stage and CERAD score, validation cohort.}

\begin{longtable}[]{@{}
  >{\raggedright\arraybackslash}p{(\columnwidth - 8\tabcolsep) * \real{0.2963}}
  >{\raggedright\arraybackslash}p{(\columnwidth - 8\tabcolsep) * \real{0.1667}}
  >{\raggedright\arraybackslash}p{(\columnwidth - 8\tabcolsep) * \real{0.1296}}
  >{\raggedright\arraybackslash}p{(\columnwidth - 8\tabcolsep) * \real{0.2037}}
  >{\raggedright\arraybackslash}p{(\columnwidth - 8\tabcolsep) * \real{0.2037}}@{}}
\toprule\noalign{}
\begin{minipage}[b]{\linewidth}\raggedright
Measure
\end{minipage} & \begin{minipage}[b]{\linewidth}\raggedright
Subtype
\end{minipage} & \begin{minipage}[b]{\linewidth}\raggedright
\emph{n}
\end{minipage} & \begin{minipage}[b]{\linewidth}\raggedright
Spearman ρ
\end{minipage} & \begin{minipage}[b]{\linewidth}\raggedright
\emph{p}
\end{minipage} \\
\midrule\noalign{}
\endhead
\bottomrule\noalign{}
\endlastfoot
Braak NFT stage & all & 225 & 0.07 & 0.29 \\
Braak NFT stage & S1 & 43 & 0.49 & 7.6~×~10\textsuperscript{−4} \\
Braak NFT stage & S2 & 41 & 0.76 & 1.1~×~10\textsuperscript{−8} \\
Braak NFT stage & S3 & 57 & -0.41 & 0.0016 \\
Braak NFT stage & S4 & 40 & 0.72 & 1.6~×~10\textsuperscript{−7} \\
Braak NFT stage & S5 & 44 & 0.64 & 2.7~×~10\textsuperscript{−6} \\
CERAD score & all & 224 & -0.06 & 0.38 \\
CERAD score & S1 & 43 & 0.54 & 1.8~×~10\textsuperscript{−4} \\
CERAD score & S2 & 41 & 0.44 & 0.0041 \\
CERAD score & S3 & 57 & -0.53 & 2.4~×~10\textsuperscript{−5} \\
CERAD score & S4 & 39 & 0.59 & 7.2~×~10\textsuperscript{−5} \\
CERAD score & S5 & 44 & 0.43 & 0.0035 \\
\end{longtable}

\endgroup

\clearpage
\subsection*{Supplementary Figures}

\begin{figure}[!htbp]
\centering
\includegraphics[width=\textwidth,height=0.78\textheight,keepaspectratio]{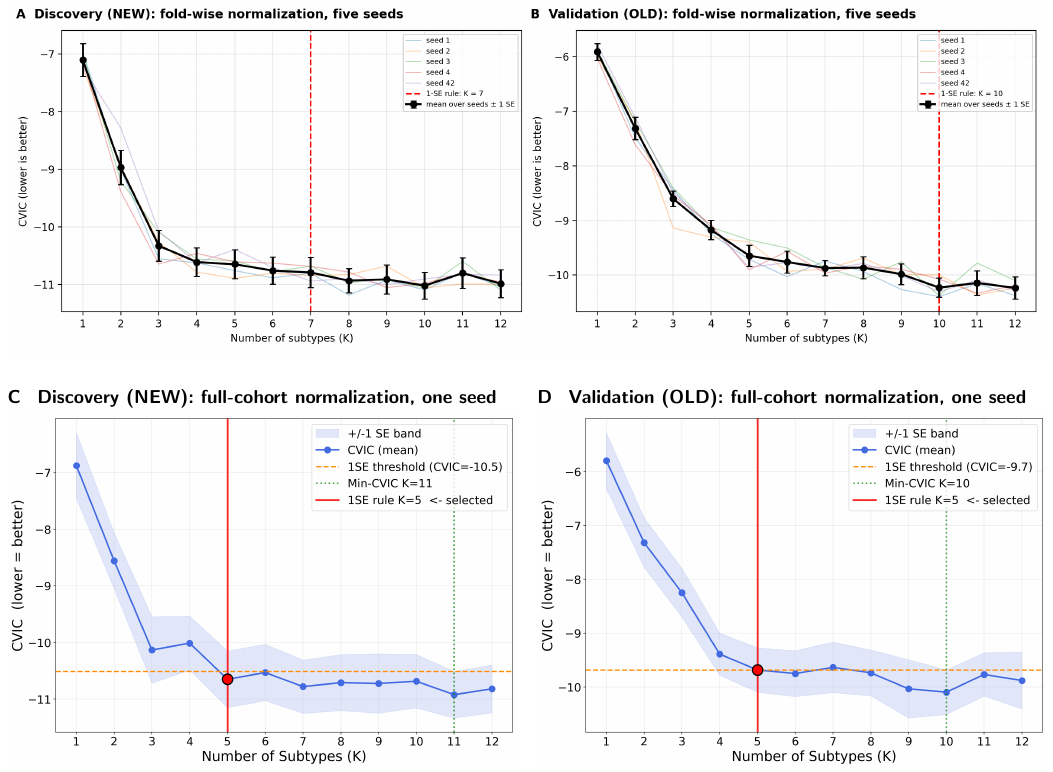}
\setcounter{figure}{1}\addtocounter{figure}{-1}
\caption{Ten-fold cross-validated selection of the number of subtypes (normalization parameters estimated within the training partitions; five random seeds): mean CVIC (lower is better) versus candidate \(K\) with a \(\pm 1\) SE band, for the (A) discovery and (B) validation cohorts. Thin lines show the five seeds (42, 1, 2, 3 and 4) and the thick line their mean ± 1 SE. The one-SE rule selected K = 4, 5, 4, 6, 3 in the discovery cohort and K = 5, 6, 6, 8, 5 in the validation cohort for the five seeds; applied to the seed-averaged curves it selected K = 7 and K = 10. The curves are nearly flat beyond K ≈ 5, and K = 5 was used for the final models (main text, Sections 2.4 and 3.2). (C, D) Single-seed analysis with normalization estimated on the full cohort, shown for comparison: the one-SE rule reached K = 5 in both cohorts (raw minimum at K = 11 in discovery and K = 10 in validation). Because held-out subjects contributed to that normalization, panels A and B are the primary analysis.}
\end{figure}

\begin{figure}[!htbp]
\centering
\includegraphics[width=0.72\textwidth,height=0.78\textheight,keepaspectratio]{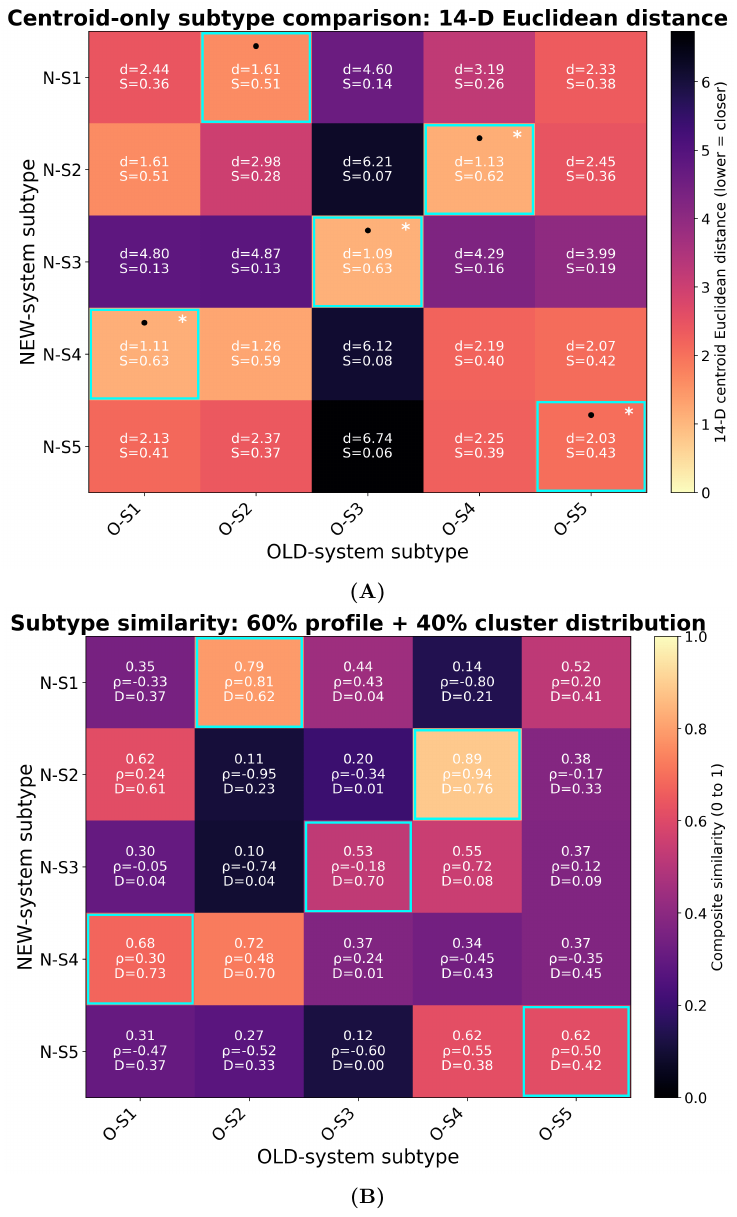}
\setcounter{figure}{2}\addtocounter{figure}{-1}
\caption{Two complementary views of the discovery-versus-validation subtype comparison in the harmonized space; brighter cells indicate greater similarity. (A) Fourteen-dimensional centroid Euclidean distance \(d\) (colour) with composite similarity \(S\) annotated; a black dot marks each discovery subtype's nearest validation centroid, an asterisk a mutual nearest-neighbour pair, and a cyan box the Hungarian-optimal assignment. (B) Composite similarity score by colour, decomposed per cell into profile (\(\rho\)) and distribution (\(D\)) components, with the Hungarian-optimal assignment boxed. Both views identify the same five pairs (N-S1\(\leftrightarrow\)O-S2, N-S2\(\leftrightarrow\)O-S4, N-S3\(\leftrightarrow\)O-S3, N-S4\(\leftrightarrow\)O-S1, N-S5\(\leftrightarrow\)O-S5), although the panels report different composite-similarity magnitudes at these cells (e.g.~N-S2\(\leftrightarrow\)O-S4: \(S = 0.62\) in A, \(0.89\) in B), reflecting differences between the two similarity computations. N-S1/O-S2 is not a mutual nearest-neighbour pair, since O-S2's nearest discovery centroid is N-S4 (\(d = 1.26\) vs.~\(1.61\)).}
\end{figure}

\begin{figure}[!htbp]
\centering
\includegraphics[width=0.75\textwidth,height=0.78\textheight,keepaspectratio]{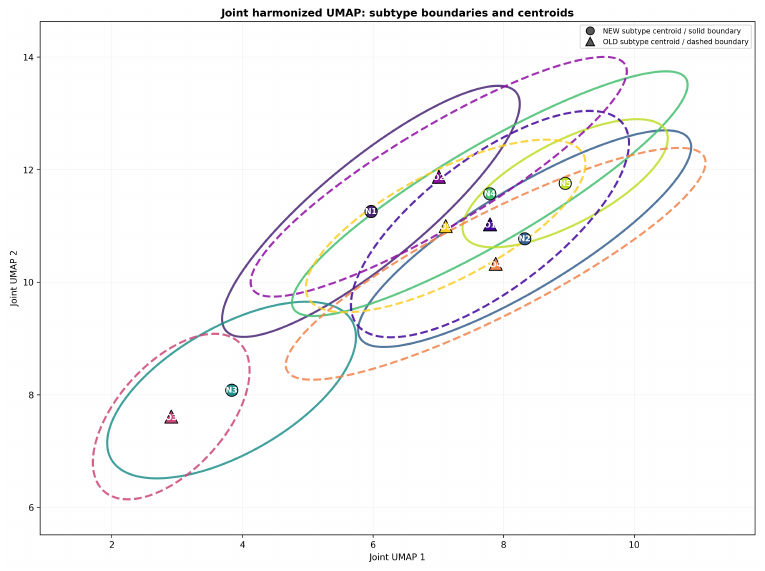}
\setcounter{figure}{3}\addtocounter{figure}{-1}
\caption{Subtype boundaries and centroids for both cohorts in a joint UMAP embedding (visualization only): discovery as circles with solid boundaries, validation as triangles with dashed boundaries; ellipses at approximately 68\% confidence. The low-pathology pair (N-S3/O-S3) forms an isolated cluster; the remaining four subtypes overlap in two dimensions, so their correspondence rests on the 14-dimensional matching.}
\end{figure}

\begin{figure}[!htbp]
\centering
\includegraphics[width=\textwidth,height=0.78\textheight,keepaspectratio]{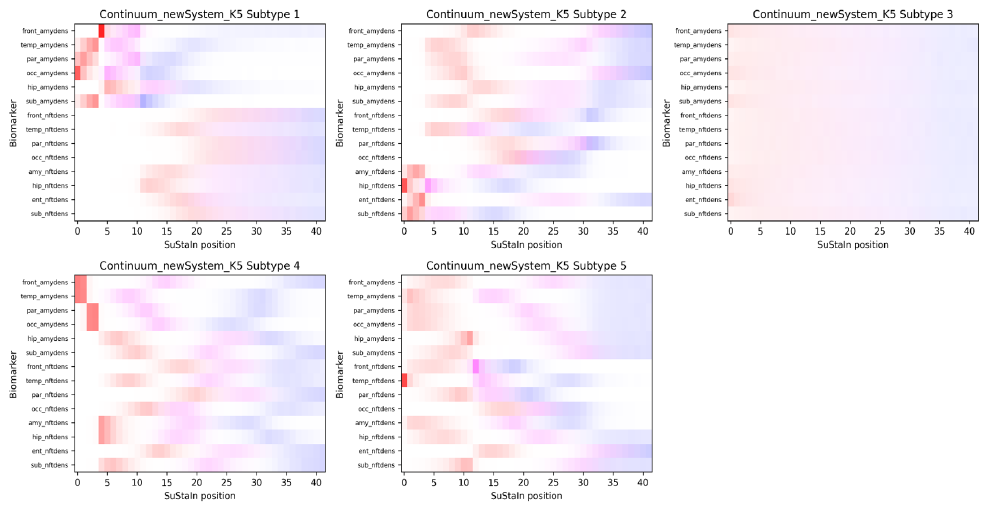}
\setcounter{figure}{4}\addtocounter{figure}{-1}
\caption{CONTINUUM five-subtype solution for the discovery cohort (\(n = 259\)) in a positional-variance-diagram-style representation, for qualitative comparison with pySuStaIn. All five subtypes are populated (44, 34, 97, 50 and 34 subjects).}
\end{figure}

\begin{figure}[!htbp]
\centering
\includegraphics[width=\textwidth,height=0.78\textheight,keepaspectratio]{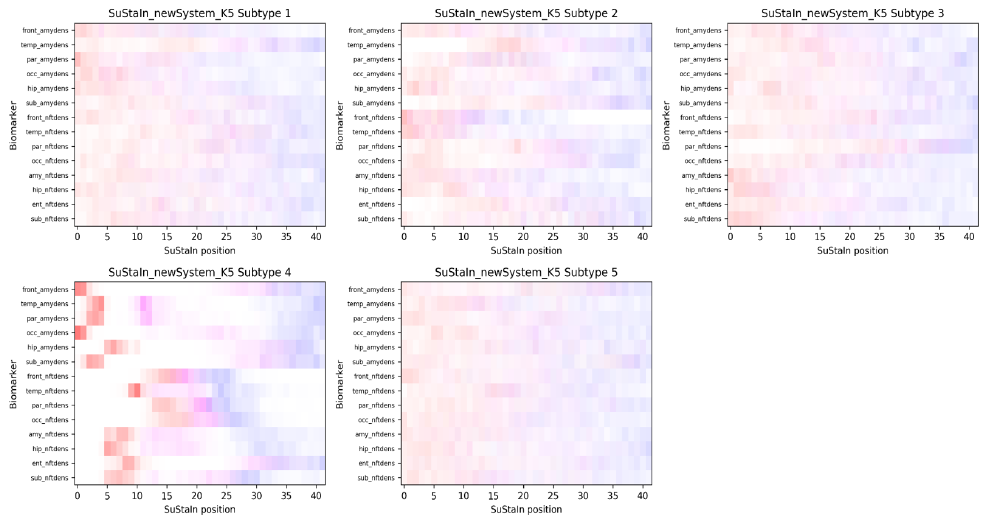}
\setcounter{figure}{5}\addtocounter{figure}{-1}
\caption{pySuStaIn positional variance diagrams for the same discovery cohort at \(K = 5\). Under maximum-posterior assignment, all 259 subjects are assigned to S1 and S2--S5 receive none; the same single-subtype assignment occurred at \(K = 10\).}
\end{figure}

\end{document}